\documentclass[journal,10pt]{IEEEtran}

\usepackage{ragged2e}
\usepackage{cite}
\usepackage{hyperref}
\usepackage{float}
\usepackage{graphicx}
\usepackage{subfigure}
\usepackage{color}
\usepackage{epstopdf}
\usepackage{amsthm,amsmath,amssymb,amsfonts,lipsum}
\usepackage{cases}
\usepackage{mathrsfs}
\usepackage{mathtools}
\usepackage{setspace}
\usepackage[ruled,linesnumbered,vlined]{algorithm2e}
\usepackage{stfloats}
\usepackage{enumerate}
\usepackage{amssymb}
\usepackage{bbm, dsfont}
\usepackage{multirow}
\usepackage[table]{xcolor}
\usepackage{bbm}
\usepackage{bm}
\allowdisplaybreaks[4]

\newtheorem{myTheo}{Theorem}

\newtheorem{myLemma}{Lemma}
\makeatletter
\newcommand{\rmnum}[1]{\romannumeral #1}
\newcommand{\Rmnum}[1]{\expandafter\@slowromancap\romannumeral #1@}

\makeatother

\begin{document}

\title{Harnessing Polarization-Aware Movable Antennas for Covert Communication}

\author{Long~Zhang,~\IEEEmembership{Member,~IEEE},
	    Yong~Chen,
	    Yao~Wang,~\IEEEmembership{Graduate Student Member,~IEEE},
	    Hongliang~Zhang,~\IEEEmembership{Member,~IEEE}
        \vspace{-0.2em}
\thanks{Long Zhang and Yong Chen are with the School of Information and Electrical Engineering, Hebei University of Engineering, Handan 056038, China (e-mail: lzhang0310@gmail.com, cyong1860@gmail.com.)}

\thanks{Yao Wang is with the State Key Labs of Integrated Service Networks, Xidian University, Xi'an 710071, China, and also with the Singapore University of Technology and Design, Singapore 487372 (email: yaow0518@gmail.com).}

\thanks{Hongliang Zhang is with the State Key Laboratory of Advanced Optical Communication Systems and Networks, School of Electronics, Peking University, Beijing 100871, China (e-mail: hongliang.zhang92@gmail.com).}
}

{}
\maketitle

\begin{abstract}

To address the limited spatial degrees of freedom (DoFs) of fixed-position antenna arrays and the lack of polarization awareness in existing movable antenna (MA)-assisted covert communication studies, this paper proposes a polarization-aware MA-assisted covert communication scheme for high-frequency quasi-static Rician channels. A unified channel model is developed to capture geometric phase shifts, antenna radiation patterns, and transceiver polarization matching efficiency, thereby enabling a joint design of the transmit MA positions and orientations, transmit beamforming, and receive antenna orientation. With the goal of maximizing achievable covert communication rate at the legitimate receiver under worst-case noise conditions, we formulate a non-convex optimization problem subject to zero-outage, covertness, transmit power budget, and antenna geometry constraints. To solve the formulated problem efficiently, an iterative algorithm based on alternating optimization is designed by decomposing the original problem into several tractable subproblems. Simulation results demonstrate that the proposed scheme superior performance gains over both the fixed-position array benchmark and position-optimized scheme without polarization control under stringent covertness constraints, while achieving enhanced energy focusing toward the legitimate receiver and deeper signal leakage suppression at the warden.

\end{abstract}


\IEEEpeerreviewmaketitle

%\vspace{-0.3cm}
\section{Introduction}
Driven by the rapid proliferation of the Internet of Things (IoT), low-altitude networks, vehicular communications, and military/emergency response systems within the emerging sixth-generation (6G) wireless ecosystem, the demand for low-probability-of-detection (LPD) transmission has been surging \cite{WangS2026}. Since conventional cryptographic techniques fail to conceal the communication behaviors themselves from adversaries, covert communication, which aims to hide the very existence of wireless transmission, has emerged as a fundamental research paradigm in physical-layer security \cite{ChenX2023}. Distinct from conventional security mechanisms that focus solely on encrypting data content against eavesdropping \cite{ZhangS2025,ZhangL2022}, covert communication imposes a far more stringent criterion: it aims to conceal the very existence of the transmission activity from a malicious warden (commonly referred to as Willie) \cite{JiaH2024}. To achieve this requirement, existing literature \cite{ChenX2023,ChenW2024} has focused on limiting Willie's detection capability while sustaining reliable data delivery from the legitimate transmitting base station (BS, denoted as Alice) to the legitimate receiver (also known as Bob). Prevailing countermeasures include power control, directional beamforming, and artificial noise injection \cite{ZhangL2024,XiongW2025}. However, these conventional strategies rely on fixed-position antenna arrays. Constrained by static hardware deployments, they are restricted to resource allocation solely within the signal processing dimension, thus restricting the utilization of additional spatial degrees of freedom (DoFs) available through flexible antenna position and orientation control.

As communication spectra extend toward high-frequency bands such as millimeter-wave (mmWave) \cite{WangLi2022}, covert transmissions are confronted with novel physical characteristics. High-frequency propagation is primarily governed by line-of-sight (LoS) links, accompanied by sparse non-LoS (NLoS) scattering \cite{DeGuzmanMF2025,WangLi2022}. This intrinsic property renders system performance highly sensitive to antenna geometric positions, array topologies, and the electromagnetic characteristics of the transceivers \cite{ZhangR2026}. In such environments, conventional fixed-position antenna arrays are significantly constrained by their lack of spatial agility \cite{ChenWG2026}. Moreover, due to limited coherence time and dominant LoS component in high-frequency bands, the channel typically remains quasi-static within a transmission block and exhibits Rician fading characteristics. Specifically, when Willie experiences superior channel conditions compared to Bob, or when their respective channels are highly spatially correlated, conventional beamforming schemes may suffer severe performance degradation \cite{HuG2024}. Accordingly, a more flexible spatial reconfiguration mechanism is needed to reshape the physical channel itself. Recently, the emergence of MA technology presents a viable means to address this limitation \cite{ZhuL2024,ZhuL2024a}. By endowing antennas with the capability to dynamically adjust their physical positions within a continuous three-dimensional (3D) space, MAs introduce additional spatial DoFs to communication systems. Recent studies have integrated MAs into covert communications, demonstrating that position optimization can flexibly reshape spatial channel responses, thereby achieving signal energy focusing at the legitimate user alongside spatial nulling at the warden \cite{MaoH2025, WangY2024, WenZ2026}.

While MA-assisted covert communication has shown considerable promise, an important yet underexplored dimension remains. Existing investigations \cite{MaoH2025,WangK2025,XieW2025}  mainly rely on the idealized assumption of isotropic antennas, which oversimplifies the electromagnetic reality of high-frequency LoS propagation by overlooking the impacts of antenna polarization and spatial orientation. In practical deployments, both half-wave dipole and patch antennas exhibit distinct polarization radiation patterns \cite{ZhangR2026,ZengS2025,DingJX2026}. The effective signal strength captured at the receiver is governed not solely by propagation distance and geometric phase shifts, but also critically by the polarization matching efficiency between the transmit and receive antennas \cite{ZhangR2025}. This implies that position optimization and orientation control serve complementary yet distinct roles. The former steers geometric phases for coherent signal combining \cite{ZhuL2024a}, while the latter manipulates polarization coupling to selectively enhance or suppress the received power at different nodes \cite{DingJ2026}. By coordinating these two dimensions, Alice can simultaneously maximize polarization-aligned energy delivery to Bob and induce polarization mismatch at Willie. In contrast, purely position-based MA designs \cite{MaoH2025,WangY2024} can only reshape geometric phase responses, and therefore cannot provide such polarization-domain leakage suppression. This motivates the concept of polarization-aware MAs \cite{ZhangR2026}, which jointly leverages spatial reconfigurability and polarization control to unlock new DoFs for covert communication.

However, realizing such a spatial configuration and polarization co-design for covert communication faces substantial technical challenges. First, in practical systems operating over high-frequency quasi-static Rician channels, Alice must strategically deploy MAs with adjustable positions and orientations, while Bob needs to configure its antenna orientation to maximize the polarization matching efficiency \cite{ZhangR2026}. This requires an accurate channel model that jointly characterizes geometric phase shifts, antenna radiation patterns, and transceiver polarization coupling. Second, the covertness constraint is inherently sensitive to the background noise uncertainty at Willie, which demands a robust worst-case formulation to ensure reliable undetectability \cite{ChenX2023, ChenW2024}. Third, the joint optimization of Alice's MA positions \cite{GengY2026}, active beamforming \cite{JiaH2024}, orientation-dependent polarization control, and Bob's receive antenna orientation involves tightly coupled variables with heterogeneous mathematical structures \cite{DingJ2026}. These coupled variables give rise to a highly non-convex problem due to complex exponential phase terms, spherical unit-norm constraints, and polarization-dependent channel responses. Although the security potential of MAs has been broadly discussed \cite{MaY2025}, and the emerging polarforming paradigm has demonstrated the benefits of polarization manipulation in isolation, their integration under stringent covertness requirements remains largely unexplored.

Against this background, for high-frequency quasi-static Rician channels, this paper proposes a polarization-aware MA-assisted covert communication scheme based on the spatial configuration and polarization co-design. Building on a polarization-aware channel model \cite{ZhangR2026}, this scheme incorporates the 3D positions and spatial orientations of the transmit MAs, and the active transmit beamforming vector for Alice, as well as the antenna orientation of the legitimate receiver into a joint optimization framework. By developing a alternating optimization (AO)-based algorithm to jointly optimize these core variables, the proposed scheme aims to maximize the covert transmission performance of the system. The main contributions of this paper are outlined below.

\begin{itemize}
	
	\item We formulate a joint optimization problem that simultaneously accounts for the positions and orientations of transmit MAs and the beamforming design at Alice, along with the orientation of receive antenna at Bob. Our goal is to maximize the achievable covert communication rate at Bob under his worst-case noise condition, while satisfying practical constraints on the zero-outage requirement, covertness, transmit power budget, and antenna geometry. This formulation effectively captures the coupled interplay between spatial reconfigurability and polarization matching, which has been overlooked in prior studies on MA-assisted covert communication.
	
	\item We develop an AO-based iterative algorithm that decomposes the formulated non-convex problem into four tractable subproblems: transmit beamforming design, receive antenna orientation optimization, MA positioning, and MA orientation optimization. Each subproblem is addressed by a solver matched to its mathematical structure, including semidefinite relaxation (SDR), Riemannian gradient ascent (RGA), successive convex approximation (SCA), and a penalty-based Broyden-Fletcher-Goldfarb-Shanno (BFGS) method. This decomposition effectively tackles the non-convexity arising from the coupled spherical manifold constraints, complex exponential phase terms, and polarization-dependent channel responses.
	
	\item We validate the effectiveness of the proposed scheme through extensive Monte Carlo simulations. Simulation results demonstrate that, under stringent covertness constraints, the proposed scheme significantly outperforms the benchmarks including fixed-position antenna array, position-optimized MA, and the schemes without polarization control. Furthermore, by leveraging the coordinated design of MA positions and polarization, it effectively achieves covert rate enhancement at Bob alongside the deep signal leakage suppression at Willie.

\end{itemize}

The rest of this paper is structured as follows.
Section \ref{section-system model and problem formulation} introduces the system model, and formulates the joint optimization problem of interest.
In Section \ref{section-optimization algorithm design}, an efficient iterative algorithm is designed to solve the resulting problem through AO framework.
The simulation results in Section \ref{section-simulation results and discussion} demonstrate the performance of the proposed scheme.
Finally, concluding remarks are provided in Section \ref{section-conclusions}.

\textit{Notations:}
Boldface lowercase letters represent column vectors (e.g., $\mathbf{a}$ and $\mathbf{b}$), while boldface uppercase letters indicate matrices (e.g., $\mathbf{A}$ and $\mathbf{B}$).
Calligraphic letters (e.g., $\mathcal{S}$ and $\mathcal{M}$) refer to sets or spaces.
For a vector or matrix, $(\cdot)^T$, $(\cdot)^*$, and $(\cdot)^H$ denote the transpose, complex conjugate, and conjugate transpose, respectively.
In addition, $(\cdot)^\star$ is used to signify an optimal solution or the optimal value.
The absolute value (or modulus) of a scalar $x$ is denoted as $|x|$, while the Euclidean norm of a vector $\mathbf{a}$ is represented by $\|\mathbf{a}\|$. Additionally, $\text{Retr}_{\mathbf{x}}(\mathbf{a})$ signifies the retraction operation that projects a tangent vector $\mathbf{a}$ located in the tangent space at the point $\mathbf{x}$ back onto the manifold.
For two vectors $\mathbf{a}$ and $\mathbf{b}$, $\mathbf{a}\cdot\mathbf{b}$ refers to their inner product.
The trace and rank with respect to (w.r.t.) a matrix are denoted by $\operatorname{Tr}(\cdot)$ and $\operatorname{Rank}(\cdot)$, respectively.
$\mathbf{A} \succeq 0$ indicates that matrix $\mathbf{A}$ is positive semi-definite.
$\mathbf{I}_L$ stands for the $L \times L$ identity matrix.
The real part of a complex-valued number $x$ is expressed as $\Re\left\lbrace x \right\rbrace$.
$\triangleq$ denotes "is defined as".
$\mathbb{R}$ and $\mathbb{C}$ denote the sets of real and complex numbers, respectively.
$\mathbb{E}[\cdot]$ and $\Pr(\cdot)$ denote the statistical expectation and probability, respectively.
Further, we denote a circularly symmetric complex Gaussian distribution with mean $\mu$ and variance $\sigma^2$ using $\mathcal{CN}\left( \mu, \sigma^2\right)$, and use $\sim$ to represent ``is distributed as''.

\section{System Model and Problem Formulation}\label{section-system model and problem formulation}

\subsection{System Description}

\begin{figure}[t]
	\vspace{-0.1cm}
	\centering
	\includegraphics[width=3.3in]{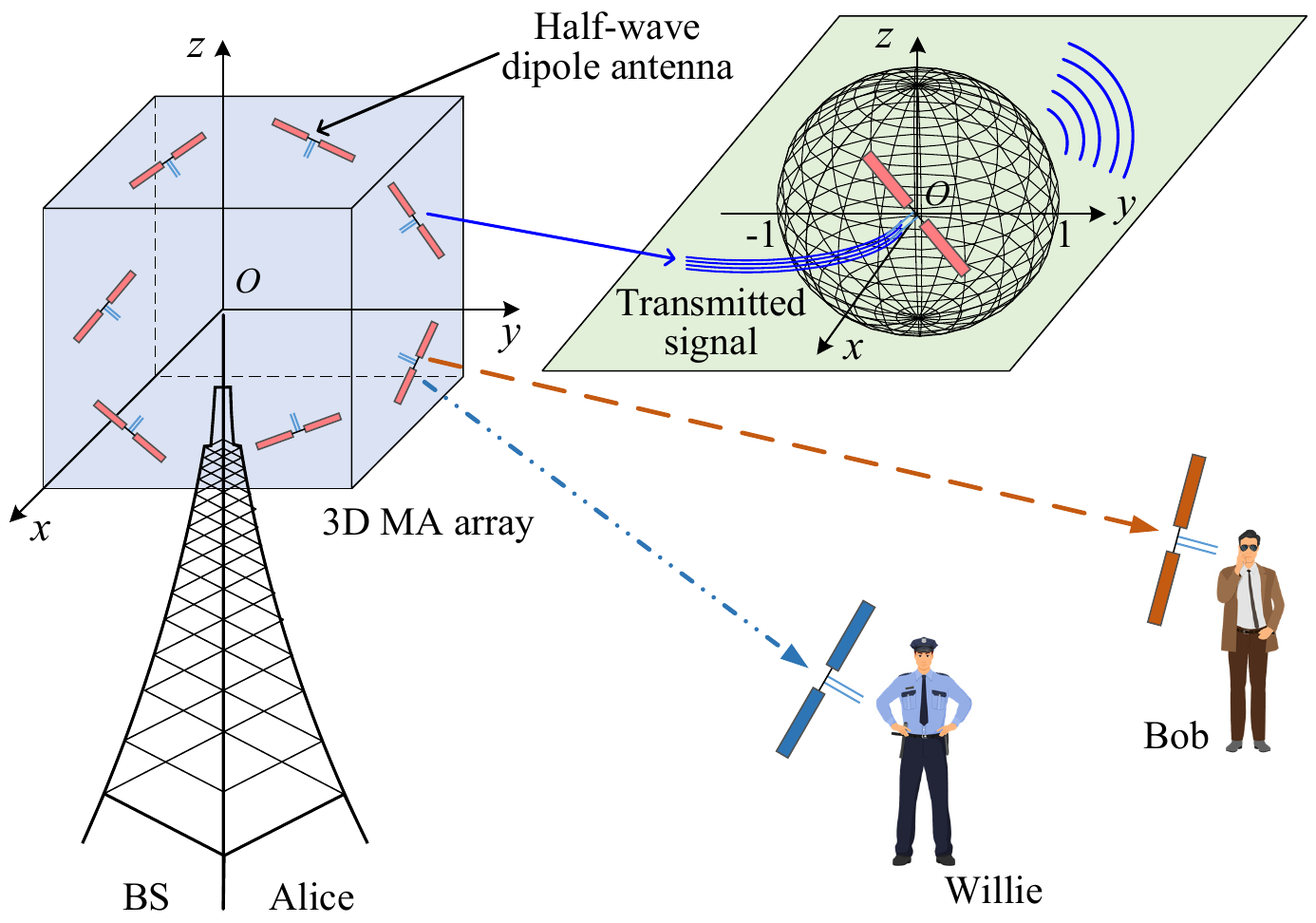}
	\vspace{-0.15cm}
	\caption{System model of polarization-aware MA aided covert communication.}
	\label{Fig-scenarioFIG}
	\vspace{-0.3cm}
\end{figure}

We consider a polarization-aware MA-assisted covert communication system that operates in a high-frequency transmission environment, as shown in Fig. \ref{Fig-scenarioFIG}. This system consists of three \textit{nodes}, namely, a transmitting BS (Alice), a legitimate receiver (Bob), and a malicious warden (Willie). Specifically, Alice is equipped with a 3D MA array that includes $M$ half-wave dipole antennas, represented by a set $\mathcal{M}=\left\lbrace 1,2,\cdots,M\right\rbrace$. Each MA is linked to the radio frequency (RF) chain through a flexible cable, with its physical movement controlled by a stepper motor \cite{ZhangY2026}. Furthermore, Bob and Willie each deploy a single half-wave dipole antenna. During the transmission of the covert signal from Alice to Bob, Willie persistently attempts to detect the existence of such communication. To minimize the detection probability at Willie, Alice proactively reshapes the polarization matching states of communication links by adjusting the 3D positions and spatial orientations of the MAs. This spatial manipulation is jointly optimized with the beamforming vector of Alice and the antenna orientation of Bob to achieve reliable covert communication.

To precisely characterize the 3D spatial configuration of all nodes within the system, a Cartesian coordinate system is established, with its origin $O$ located at the reference center of Alice's MA array. The position of each MA $m\in\mathcal{M}$ at Alice can thus be denoted by $\mathbf{p}_m = [x_m, y_m, z_m]^{T} \in \Omega$, where $\Omega$ refers to the 3D movable region for all MAs, defined as a cube with edge length $L$ centered at origin $O$. The corresponding orientation is given by a unit vector $\mathbf{u}_m = [u_{x,m}, u_{y,m}, u_{z,m}]^{T}$. Moreover, Bob's antenna is located at $\mathbf{p}_{\mathrm{B}} = [x_{\mathrm{B}}, y_{\mathrm{B}}, z_{\mathrm{B}}]^{T}$, and its adjustable orientation is expressed as a unit vector $\mathbf{u}_{\mathrm{B}} = [u_{x,\mathrm{B}}, u_{y,\mathrm{B}}, u_{z,\mathrm{B}}]^{T}$. In contrast, Willie's antenna is fixed at $\mathbf{p}_{\mathrm{W}} = [x_{\mathrm{W}}, y_{\mathrm{W}}, z_{\mathrm{W}}]^{T}$, with a constant orientation given by a unit vector $\mathbf{u}_{\mathrm{W}} = [u_{x,\mathrm{W}}, u_{y,\mathrm{W}}, u_{z,\mathrm{W}}]^{T}$.

\vspace{-0.2cm}
\subsection{Channel Model}

In a high-frequency transmission environment, signal propagation is predominantly characterized by a dominant LoS path, accompanied by sparse multipath scattering \cite{DeGuzmanMF2025}. Also, limited by the finite coherence time, the channel state generally remains constant only within a single transmission block. Integrating these physical characteristics in both spatial and temporal dimensions, all considered communication links are uniformly modeled as quasi-static Rician block fading channels \cite{ChenWG2026}. \textit{For notational simplicity, let the two receiving nodes, Bob and Willie, constitute a set $\left\lbrace \mathrm{B}, \mathrm{W}\right\rbrace$.} Based on the polarization-aware MA framework \cite{ZhangR2026}, the communication channel from each MA $m$ at Alice to the receiving node $k \in \{\mathrm{B}, \mathrm{W}\}$ is established. The resulting overall channel gain vector is denoted as $\mathbf{h}_{k} = [h_{1,k}, h_{2,k}, \dots, h_{M,k}]^{T}$, which is composed of a deterministic LoS component $\mathbf{h}_{k}^{\mathrm{LoS}}$ and a random NLoS scattering component $\mathbf{h}_{k}^{\mathrm{NLoS}}$. As in \cite{WangLi2022}, the channel gain vector can be specified as

\vspace{-0.3cm}
\begin{equation}
	\mathbf{h}_{k} = \sqrt{\frac{K}{K+1}} \mathbf{h}_{k}^{\mathrm{LoS}} + \sqrt{\frac{1}{K+1}} \mathbf{h}_{k}^{\mathrm{NLoS}},\;\forall k \in \{\mathrm{B}, \mathrm{W}\},
\end{equation}
where $K$ represents the Rician factor. 

The far-field planar wave model is adopted to characterize the LoS propagation in this paper. This channel model comprehensively incorporates the polarization radiation characteristics of the transmitted electric field, the polarization matching efficiency at the receive antenna, the basic complex channel gain, and the geometric phase shift induced by the antenna displacements. Specifically, the LoS channel vector is given by $\mathbf{h}_{k}^{\mathrm{LoS}} = [h_{1,k}^{\mathrm{LoS}}, h_{2,k}^{\mathrm{LoS}}, \dots, h_{M,k}^{\mathrm{LoS}}]^{T}$, and according to \cite{ZhangR2026,ZhangR2025}, the $m$-th element $h_{m,k}^{\mathrm{LoS}}$ is explicitly expressed as

\vspace{-0.3cm}
\begin{equation}
	h_{m,k}^{\mathrm{LoS}}\left( \mathbf{p}_m, \mathbf{u}_m, \mathbf{p}_k, \mathbf{u}_k\right)\nonumber\,\,\,\,\,\,\,\,\,\,\,\,\,\,\,\,\,\,\,\,\,\,\,\,\,\,\,\,\,\,\,\,\,\,\,\,\,\,\,\,\,\,\,\,\,\,\,\,\,
\end{equation}
\vspace{-0.4cm}
\begin{equation}\label{LoS channel vector}
	= A\left(\theta_{m,k}^{\mathrm{tx}}\right) \cdot \eta\left( \theta_{m,k}^{\mathrm{rx}}, \alpha_{m,k}\right) \cdot G_k^{\mathrm{LoS}} \cdot e^{j \frac{2\pi}{\lambda} \frac{\mathbf{p}_k \cdot \mathbf{p}_m}{\|\mathbf{p}_{k}\|}}.
\end{equation}

Regarding the electromagnetic properties within the LoS component, the electric field radiation gain $A(\theta_{m,k}^{\mathrm{tx}})$ in \eqref{LoS channel vector} depends on the angle of departure (AoD), denoted as $\theta_{m,k}^{\mathrm{tx}} \in [0, \pi]$. Geometrically, AoD is defined as the angle between orientation vector $\mathbf{u}_{m}$ of MA $m$ at Alice and the direction of electromagnetic wave propagation $\mathbf{p}_{k} - \mathbf{p}_{m}$. Under the far-field condition, the communication distance significantly exceeds the physical dimension of antenna moving region $\Omega$, i.e., $\|\mathbf{p}_{k}\| \gg \|\mathbf{p}_{m}\|$. Therefore, the propagation direction $\mathbf{p}_{k} - \mathbf{p}_{m}$ can be reasonably approximated as parallel to position vector $\mathbf{p}_{k}$. As a result, the cosine of AoD can be approximated by the inner product of $\mathbf{u}_{m}$ and $\mathbf{p}_{k}$, which yields

\vspace{-0.1cm}
\begin{equation}
	\cos \theta_{m,k}^{\mathrm{tx}} \approx \frac{\mathbf{u}_{m} \cdot \mathbf{p}_{k}}{\|\mathbf{p}_{k}\|}.
\end{equation}
Therefore, the electric field radiation gain can be expressed by

\vspace{-0.2cm}
\begin{equation}
	A(\theta_{m,k}^{\mathrm{tx}}) = \frac{\cos\left(\frac{\pi}{2} \cos\theta_{m,k}^{\mathrm{tx}}\right)}{\sin\theta_{m,k}^{\mathrm{tx}}}.
\end{equation}

Upon signal arrival at the receiving node, the polarization matching efficiency $\eta(\theta_{m,k}^{\mathrm{rx}}, \alpha_{m,k})$ in (\ref{LoS channel vector}) is jointly determined by the angle of arrival (AoA), denoted as $\theta_{m,k}^{\mathrm{rx}} \in [0, \frac{\pi}{2}]$, and the polarization matching angle, defined by $\alpha_{m,k} \in [0, \pi]$. Specifically, the AoA is the angle between the normal vector of the receive antenna surface, denoted as $\mathbf{n}_{k}^{\perp}$, and the incident wave direction $\mathbf{p}_{k}$, where
\begin{equation}
	\mathbf{n}_{k}^{\perp} = \frac{\mathbf{p}_{k} - (\mathbf{p}_{k} \cdot \mathbf{u}_{k})\mathbf{u}_{k}}{\|\mathbf{p}_{k} - (\mathbf{p}_{k} \cdot \mathbf{u}_{k})\mathbf{u}_{k}\|}.
\end{equation}
The polarization matching angle is defined as the angle between the polarization direction of the incident wave, denoted as $\mathbf{e}_{m,k}^{\mathrm{rx}}$, and the orientation $\mathbf{u}_{k}$ of the receive antenna. The physical expression for this polarization direction is
\begin{equation}
	\mathbf{e}_{m,k}^{\mathrm{rx}} = \frac{\mathbf{u}_{m} - \left( \mathbf{u}_{m} \cdot \frac{\mathbf{p}_{k}}{\|\mathbf{p}_{k}\|} \right) \frac{\mathbf{p}_{k}}{\|\mathbf{p}_{k}\|}}{\left\| \mathbf{u}_{m} - \left( \mathbf{u}_{m} \cdot \frac{\mathbf{p}_{k}}{\|\mathbf{p}_{k}\|} \right) \frac{\mathbf{p}_{k}}{\|\mathbf{p}_{k}\|} \right\|}.
\end{equation}

To characterize the equivalent polarization coupling loss at the receive antenna induced by polarization mismatch and interface reflection, the Fresnel reflection coefficients are introduced to model the distinct polarization components. Let $\Gamma_{\parallel,k}$ and $\Gamma_{\perp,k}$ denote the energy reflection coefficients for parallel and perpendicular polarizations, respectively. Both of them depend on the relative permittivity of the antenna material, denoted by $\varepsilon_{r}$, and the antenna orientation, i.e.,
\begin{align}
	&\Gamma_{\parallel,k} = \frac{\sqrt{\varepsilon_{r} - \sin^{2}\theta_{m,k}^{\mathrm{rx}}} - \varepsilon_{r} \cos\theta_{m,k}^{\mathrm{rx}}}{\sqrt{\varepsilon_{r} - \sin^{2}\theta_{m,k}^{\mathrm{rx}}} + \varepsilon_{r} \cos\theta_{m,k}^{\mathrm{rx}}}, \\
	&\Gamma_{\perp,k} = \frac{\sqrt{\varepsilon_{r} - \sin^{2}\theta_{m,k}^{\mathrm{rx}}} - \cos\theta_{m,k}^{\mathrm{rx}}}{\sqrt{\varepsilon_{r} - \sin^{2}\theta_{m,k}^{\mathrm{rx}}} + \cos\theta_{m,k}^{\mathrm{rx}}}.
\end{align}
Consequently, the polarization matching efficiency of interest can be expressed as
\begin{equation}\label{polarization matching efficiency}
	% 将整个公式缩放至栏宽的 89% 左右（比例可根据实际微调，如 0.90 或 0.88）
	\resizebox{0.91\linewidth}{!}{$
		\eta(\theta_{m,k}^{\mathrm{rx}}, \alpha_{m,k}) = \sqrt{1 - |\Gamma_{\parallel, k}|^2 \cos^2\alpha_{m,k} - |\Gamma_{\perp, k}|^2 \sin^2\alpha_{m,k}}.
		$}
\end{equation}

Under the far-field LoS condition, the basic complex channel gain $G_{k}^{\mathrm{LoS}}$ in \eqref{LoS channel vector} is fundamentally governed by the free-space path loss and the basic phase shift resulting from propagation. Its explicit mathematical expression is
\begin{equation}\label{basic complex channel gain}
	G_{k}^{\mathrm{LoS}} = \frac{2 j c \mu_{1}}{A_{\mathrm{F}}}\cdot\frac{e^{-j \frac{2\pi}{\lambda} \|\mathbf{p}_{k}\|}}{4\pi \|\mathbf{p}_{k}\|},
\end{equation}
where $c$ denotes the speed of light, $A_{\mathrm{F}}$ is the antenna factor used to convert the electric field amplitude into voltage, $\mu_{1}$ represents the magnetic permeability of the air, and $\lambda$ is the signal wavelength.

It is worth noting that in high-frequency transmission environment, the NLoS paths typically experience more severe attenuation and notable depolarization effects compared to their LoS counterparts. Therefore, we model the NLoS channel vector as $\mathbf{h}_k^{\mathrm{NLoS}} \sim \mathcal{CN}\left( \mathbf{0}, \left| G_k^{\mathrm{LoS}}\right| ^2 \mathbf{I}_M\right) $ with a consistent free-space path loss in \eqref{basic complex channel gain}.

\vspace{-0.0cm}
\subsection{Signal Model}
Based on the quasi-static block fading characteristics of the adopted channels, similar to \cite{WangLi2022}, we consider that the channel states of all links remain invariant within a single transmission process, i.e., a single transmission block. Therefore, the transmitted signal vector from Alice can be expressed as

\vspace{-0.1cm}
\begin{equation}
	\mathbf{x} = \mathbf{w}s \in \mathbb{C}^{M \times 1},
\end{equation}
where $s \sim \mathcal{CN}(0,1)$ represents the covert information symbol intended for Bob, and $\mathbf{w} \in \mathbb{C}^{M \times 1}$ denotes the corresponding beamforming vector at Alice. Moreover, the transmit power of Alice is bounded by a maximum power budget $P_{\max}$, which satisfies $\mathbb{E}[\|\mathbf{x}\|^2] = \|\mathbf{w}\|^2 \le P_{\max}$. 

In practical non-ideal environment, the receiving nodes inevitably experience noise uncertainty. Therefore, we employ a log-uniform distribution model, assuming that the background noise power $\sigma_k^2$ at receiving node $k$ follows the probability density function (PDF) \cite{WangY2024}, given by
\begin{equation}\label{log-uniform distribution model}
	f_{\sigma_k^2}(x) = \frac{1}{2x \ln \rho}, \quad x \in \left[ \frac{\sigma_0^2}{\rho}, \rho \sigma_0^2 \right],
\end{equation}
where $\rho \ge 1$ is the parameter quantifying the degree of noise uncertainty, and $\sigma_0^2$ denotes the nominal noise power.

Utilizing the aforementioned models for the channel and transmitted signal, the signal received at receiving node $k$ can be expressed as
\begin{equation}
	y_k = \mathbf{h}_k^{H} \mathbf{x} + n_k,
\end{equation}
where $n_k \sim \mathcal{CN}(0, \sigma_k^2)$ is the additive white Gaussian noise (AWGN) at receiving node $k$. 

The achievable covert communication rate (in bits/s/Hz) for Bob, normalized by the bandwidth, can be thus defined as
\begin{equation}
	R_{\mathrm{B}} = \log_2 \left( 1 + \frac{\left| \mathbf{h}_{\mathrm{B}}^{H} \mathbf{w}\right| ^2}{\sigma_{\mathrm{B}}^2} \right).
\end{equation}

Let $R_{\min}$ denote the predefined target transmission rate from Alice to Bob. Due to the presence of noise uncertainty at Bob, a communication outage occurs when the instantaneous achievable rate $R_{\mathrm{B}}$ falls below $R_{\min}$. By defining the threshold parameter as $\beta = 2^{R_{\min}} - 1$ \cite{WangY2024}, the outage probability for covert communication can be expressed as
\begin{equation}
	P_{\mathrm{out}} = \Pr\left( R_{\mathrm{B}} < R_{\min}\right) = \Pr \left( \sigma_{\mathrm{B}}^2 > \frac{\left| \mathbf{h}_{\mathrm{B}}^{H} \mathbf{w}\right| ^2}{\beta} \right).
\end{equation}

Under the log-uniform noise model in \eqref{log-uniform distribution model}, the closed-form expression for the outage probability can be derived as
\begin{equation}
	P_{\mathrm{out}} = \left\{
	% @{} 移除两端空白， @{\;} 将列间距设置得比默认小很多
	\begin{array}{@{}l@{\;}l@{}}
		1, & \left| \mathbf{h}_\mathrm{B}^H \mathbf{w}\right| ^2 \le \frac{\sigma_0^2}{\rho} \beta, \\
		\frac{1}{2\ln \rho} \ln\left( \frac{\rho \sigma_0^2 \beta}{\left| \mathbf{h}_\mathrm{B}^H \mathbf{w}\right| ^2} \right), & 
		% 使用 \! 压缩 < 符号两侧的默认数学空格
		\frac{\sigma_0^2}{\rho} \beta \!<\! \left| \mathbf{h}_\mathrm{B}^H \mathbf{w}\right| ^2 \!<\! \rho \sigma_0^2 \beta, \\
		0, & \left| \mathbf{h}_\mathrm{B}^H \mathbf{w}\right| ^2 \ge \rho \sigma_0^2 \beta.
	\end{array}
	\right.
\end{equation}

\vspace{-0.2cm}
\subsection{Detection at Willie}

Acting as a detector, Willie aims to detect the existence of covert signal transmission from Alice to Bob by employing a radiometer. In the asymptotic regime, Willie gathers an infinite number of signal samples within a single transmission block. The corresponding test statistic is asymptotically equivalent to the expected average power of the received signal \cite{ZhangY2023}. Consequently, this detection problem can be formulated as the following binary hypothesis test
\begin{equation}
	P_{\mathrm{W}} = 
	\begin{cases} 
		\sigma_{\mathrm{W}}^2, & \mathcal{H}_0: \mathbf{x} = \mathbf{0}, \\ 
		\left| \mathbf{h}_{\mathrm{W}}^{H} \mathbf{w}\right|^2 + \sigma_{\mathrm{W}}^2, & \mathcal{H}_1: \mathbf{x} \neq \mathbf{0}.
	\end{cases}
\end{equation}

Willie executes the decision rule by comparing the observed average power $P_{\mathrm{W}}$ against a predefined threshold $\tau$. Consequently, the probabilities of false alarm and missed detection for this binary hypothesis testing are, respectively, given as
\begin{align}
	&P_{\mathrm{FA}} = \Pr\left( \sigma_{\mathrm{W}}^2 > \tau\right), \\
	&P_{\mathrm{MD}} = \Pr\left(\left| \mathbf{h}_{\mathrm{W}}^{H} \mathbf{w}\right| ^2 + \sigma_{\mathrm{W}}^2 < \tau\right).
\end{align}

To fulfill the covertness requirement for the communication link between Alice and Bob, it is imperative to ensure that Willie's minimum detection error probability satisfies
\begin{equation}
	P_{\mathrm{E}}^{\star}= \min_{\tau} (P_{\mathrm{FA}} + P_{\mathrm{MD}}) \geq 1 - \varepsilon,
\end{equation}
where $\varepsilon$ denotes the predefined covertness parameter. Based on the log-uniform noise model in (\ref{log-uniform distribution model}), the most severe detection environment occurs at the lower bound of the noise power, i.e., $\sigma_{\mathrm{W}}^2 = \sigma_0^2/\rho$. To reliably maintain covertness under this worst-case scenario, the signal power leaked from Alice to Willie must not exceed a maximum tolerable threshold $P_{\mathrm{th}}$. According to \cite{WangK2025,ChengZ2025}, such a threshold is determined by
\begin{equation}
	\left| \mathbf{h}_{\mathrm{W}}^{H} \mathbf{w}\right| ^2 \leq \left( \rho^{2\varepsilon} - 1\right)  \frac{\sigma_0^2}{\rho} \triangleq P_{\mathrm{th}}.
\end{equation}

\vspace{-0.3cm}
\subsection{Problem Formulation}

To maximize the covert communication performance, this paper proposes the joint optimization of Alice's MA positions, denoted as $\mathbf{p}_{\mathrm{A}} = \{\mathbf{p}_{m}\}_{m=1}^{M}$, MA orientation $\mathbf{u}_{\mathrm{A}} = \{\mathbf{u}_{m}\}_{m=1}^{M}$, and transmit beamforming $\mathbf{w}$, along with Bob's antenna orientation $\mathbf{u}_{\mathrm{B}}$. Considering the quasi-static block fading characteristics of the wireless channels, it is assumed that Alice has acquired the perfect instantaneous channel state information (CSI)\footnote{Practically, the continuous CSI of MAs can be efficiently reconstructed via compressed sensing with limited discrete measurements \cite{XiaoZ2024}. Although perfect CSI of Willie is idealized, it provides a theoretical upper bound for assessing MA-assisted covert communications \cite{YangH2026}.}, denoted by $\mathbf{h}_{k}$, prior to each transmission. Building upon this deterministic instantaneous channel prior knowledge, to guarantee the high stability of the covert transmission, we employ a zero communication outage probability to satisfy the requirement for ultra-reliability. As a result, the optimization objective is to maximize the achievable covert transmission rate $R_{\mathrm{B}}$ under Bob's worst-case noise condition, i.e., $\sigma_{\mathrm{B}}^2 = \rho \sigma_0^2$, subject to the zero-outage requirement, covertness, power budget, and antenna physical constraints. This optimization problem is specifically formulated as follows
\begin{subequations}
	\label{eq_P0}
	\begin{align}
		\negmedspace\negmedspace\mathrm{P}0:\negmedspace \max_{\mathbf{p}_{\mathrm{A}}, \mathbf{u}_{\mathrm{A}}, \mathbf{w}, \mathbf{u}_{\mathrm{B}}} \, & R_{\mathrm{B}} = \log_2 \left( 1 + \frac{\left| \mathbf{h}_{\mathrm{B}}^{H} \mathbf{w}\right| ^2}{\rho \sigma_0^2} \right) \label{eq_P0_obj} \\
		\text{s.t.} \quad\,\,\,\, & \left| \mathbf{h}_{\mathrm{B}}^{H} \mathbf{w}\right| ^2 \ge \rho \sigma_0^2 \beta, \label{eq_P0_c1} \\
		& \left| \mathbf{h}_{\mathrm{W}}^{H} \mathbf{w}\right| ^2 \le P_{\mathrm{th}}, \label{eq_P0_c2} \\
		& \left\| \mathbf{w}\right\| ^2 \le P_{\max}, \label{eq_P0_c3} \\
		& \left\| \mathbf{p}_{m} - \mathbf{p}_{m'}\right\| \ge d_{\min},\,\forall m \neq m^{\prime}\in\mathcal{M} \label{eq_P0_c4} \\
		& \mathbf{p}_{m} \in \Omega,\;\forall m\in\mathcal{M}, \label{eq_P0_c5} \\
		& \left\| \mathbf{u}_{m}\right\| = 1, \left\| \mathbf{u}_{\mathrm{B}}\right\| = 1,\;\forall m\in\mathcal{M}. \label{eq_P0_c6}
	\end{align}
\end{subequations}
In $\mathrm{P0}$, constraint \eqref{eq_P0_c1} enforces the zero-outage probability, guaranteeing the target rate even under Bob's worst-case noise uncertainty. Constraint \eqref{eq_P0_c2} ensures communication covertness by strictly bounding the maximum signal leakage to Willie. Constraint \eqref{eq_P0_c3} limits Alice's transmit power budget. To avert physical collision and mitigate the spatial mutual coupling, constraint \eqref{eq_P0_c4} imposes a minimum inter-antenna spacing $d_{\min}$. Furthermore, constraint \eqref{eq_P0_c5} restricts the MAs within the feasible 3D moving region $\Omega$. Finally, constraint \eqref{eq_P0_c6} guarantees that all antenna orientation vectors maintain a unit norm.

\section{Optimization Algorithm Design}\label{section-optimization algorithm design}
Problem $\mathrm{P}0$ is a non-convex optimization problem involving multiple highly coupled variables, i.e., $\mathbf{w}, \mathbf{u}_{\mathrm{B}}, \mathbf{p}_{\mathrm{A}}, \mathbf{u}_{\mathrm{A}}$. Due to the presence of non-convex spherical manifold constraints and complex exponential phase terms, obtaining a global optimal solution directly is mathematically intractable. To tackle this challenge, we propose a tractable solution framework based on AO. The core idea is to decouple $\mathrm{P}0$ into four tractable subproblems, which are optimized iteratively: \rmnum{1}) the transmit beamforming vector $\mathbf{w}$ is optimized via SDR; \rmnum{2}) Bob's antenna orientation $\mathbf{u}_{\mathrm{B}}$ is updated using a RGA algorithm; \rmnum{3}) the non-convex geometric and phase constraints associated with the MA position $\mathbf{p}_{\mathrm{A}}$ are handled by SCA; and \rmnum{4}) the highly nonlinear subproblem concerning the MA orientation $\mathbf{u}_{\mathrm{A}}$ is efficiently solved by combining a spherical coordinate transformation with a quadratic penalty method.

\vspace{-0.2cm}
\subsection{Transmit Beamforming Optimization}

For fixed $\mathbf{u}_{\mathrm{B}}$, $\mathbf{p}_{\mathrm{A}}$, and $\mathbf{u}_{\mathrm{A}}$, the channel vectors $\mathbf{h}_{\mathrm{B}}$ and $\mathbf{h}_{\mathrm{W}}$ reduce to deterministic complex constant vectors. Under this condition, maximizing the covert communication rate is strictly equivalent to maximizing the signal power at Bob. Consequently, the subproblem to optimize the transmit beamforming $\mathbf{w}$ at Alice is formulated as

\vspace{-0.5cm}	
\begin{subequations}
	\begin{align}
		\mathrm{P}1:\; \max_{\mathbf{w}} \quad & \left| \mathbf{h}_{\mathrm{B}}^{H} \mathbf{w}\right| ^2 \label{eq_P1_obj} \\
		\text{s.t.}\;\,\,\,\,\,&\eqref{eq_P0_c1}, \eqref{eq_P0_c2},\eqref{eq_P0_c3}.
	\end{align}
\end{subequations}

Subproblem $\mathrm{P}1$ is a non-convex quadratically constrained quadratic programming (QCQP) problem. To bypass this non-convexity, we employ the SDR technique by defining a positive semi-definite covariance matrix $\mathbf{W} = \mathbf{w}\mathbf{w}^{H} \succeq 0$ with $\operatorname{Rank}(\mathbf{W}) = 1$ \cite{ZhouX2025}. Meanwhile, the channel covariance matrix is defined as $\mathbf{H}_k = \mathbf{h}_k \mathbf{h}_k^{H}$. By utilizing the matrix trace identity $\left| \mathbf{h}_k^{H} \mathbf{w}\right| ^2 = \operatorname{Tr}(\mathbf{H}_k \mathbf{W})$ to linearize \eqref{eq_P0_c1}-\eqref{eq_P0_c3}, and then dropping the non-convex rank-one constraint, $\mathrm{P}1$ can be relaxed into the following convex semidefinite programming (SDP) problem

\vspace{-0.5cm}	
\begin{subequations}
	\begin{align}
		\mathrm{P}1.1:\;  \max_{\mathbf{W}} \quad & \operatorname{Tr}(\mathbf{H}_{\mathrm{B}} \mathbf{W}) \label{eq_P11_obj} \\
		\text{s.t.} \quad\, & \operatorname{Tr}(\mathbf{H}_{\mathrm{B}} \mathbf{W}) \ge \rho \sigma_0^2 \beta, \label{eq_P11_c1} \\
		& \operatorname{Tr}(\mathbf{H}_{\mathrm{W}} \mathbf{W}) \le P_{\mathrm{th}}, \label{eq_P11_c2} \\
		& \operatorname{Tr}(\mathbf{W}) \le P_{\max}, \label{eq_P11_c3} \\
		& \mathbf{W} \succeq 0. \label{eq_P11_c4}
	\end{align}
\end{subequations}

Problem $\mathrm{P}1.1$ can be effectively addressed to find its global optimal solution $\mathbf{W}^{\star}$ by utilizing a standard interior-point solver. When the global optimal solution precisely fulfills the rank-one condition, i.e., $\operatorname{Rank}(\mathbf{W}^{\star}) = 1$, the optimal beamforming vector can be accurately retrieved through eigenvalue decomposition (EVD), which is given by
\begin{equation}\label{EVD}
	\mathbf{W}^{\star} = \lambda_1 \mathbf{v}_1 \mathbf{v}_1^{H} \Rightarrow \mathbf{w}^{\star} = \sqrt{\lambda_1} \mathbf{v}_1,
\end{equation}
where $\lambda_1$ and $\mathbf{v}_1$ denote the maximum eigenvalue of $\mathbf{W}^{\star}$ and its corresponding principal eigenvector, respectively.

Conversely, if $\operatorname{Rank}(\mathbf{W}^{\star}) > 1$, the Gaussian randomization technique is employed to approximate a high-quality feasible solution \cite{ZhouX2025}. Specifically, based on $\mathbf{W}^{\star}$, we generate $N$ independent random vectors, with each denoted as $\mathbf{w}_n \sim \mathcal{CN}(\mathbf{0}, \mathbf{W}^{\star})$, for $n = 1, 2, \cdots, N$. To guarantee the feasibility of the extracted solution, a reconstruction mechanism based on a dynamic scaling factor $c_n$ is developed, whose theoretical reliability is established in \textbf{Lemma \ref{lemma1}}.

\begin{myLemma}\label{lemma1}
	For any random vector $\mathbf{w}_n$ generated via Gaussian randomization, by introducing the dynamic scaling factor
	\begin{equation}
		c_n = \min \left( \sqrt{\frac{P_{\mathrm{th}}}{\mathbf{w}_n^{H} \mathbf{H}_{\mathrm{W}} \mathbf{w}_n}}, \sqrt{\frac{P_{\max}}{\left\| \mathbf{w}_n\right\| ^2}} \right),
	\end{equation}
	the constructed candidate solution $\widetilde{\mathbf{w}}_n = c_n \mathbf{w}_n$ is guaranteed to satisfy both covertness constraint \eqref{eq_P11_c2} and power budget constraint \eqref{eq_P11_c3} in problem $\mathrm{P}1.1$.
\end{myLemma}

\begin{proof}
	Substituting the candidate solution $\widetilde{\mathbf{w}}_n= c_n \mathbf{w}_n$ into the leakage power expression in \eqref{eq_P11_c2} yields $\widetilde{\mathbf{w}}_n^{H} \mathbf{H}_{\mathrm{W}} \widetilde{\mathbf{w}}_n = c_n^2 (\mathbf{w}_n^{H} \mathbf{H}_{\mathrm{W}} \mathbf{w}_n)$. According to the minimum value definition of $c_n$, we have $c_n^2 \le \frac{P_{\mathrm{th}}}{\mathbf{w}_n^{H} \mathbf{H}_{\mathrm{W}} \mathbf{w}_n}$. Therefore, it must hold that $\widetilde{\mathbf{w}}_n^{H} \mathbf{H}_{\mathrm{W}} \widetilde{\mathbf{w}}_n \le P_{\mathrm{th}}$. By the same logic, the power constraint $\left\| \widetilde{\mathbf{w}}_n\right\| ^2 = c_n^2 \left\| \mathbf{w}_n\right\| ^2 \le P_{\max}$ holds universally.
\end{proof}

By applying the dynamic scaling in \textbf{Lemma \ref{lemma1}}, we obtain a set of feasible candidate solutions $\{\widetilde{\mathbf{w}}_{n}\}_{n=1}^{N}$ that all satisfy constraints \eqref{eq_P11_c2} and \eqref{eq_P11_c3}. Subsequently, from the feasible subset that satisfies the zero-outage probability constraint in  \eqref{eq_P11_c1} , we select the candidate solution $\mathbf{w}_{\mathrm{cand}}$ that maximizes the legitimate received power as follows
\begin{subequations}
	\begin{align}
		\mathbf{w}_{\mathrm{cand}} = \arg \max_{\widetilde{\mathbf{w}}_n} \quad & \widetilde{\mathbf{w}}_n^{H} \mathbf{H}_{\mathrm{B}} \widetilde{\mathbf{w}}_n \\
		\text{s.t.} \quad\,\,\,\, & \widetilde{\mathbf{w}}_n^{H} \mathbf{H}_{\mathrm{B}} \widetilde{\mathbf{w}}_n \ge \rho \sigma_0^2 \beta.
	\end{align}
\end{subequations}

To strictly guarantee the monotonic convergence of the proposed AO algorithm during the outer iterations, we adopt a monotonicity-preserving update mechanism for the $(i+1)$-th iteration update. The newly generated candidate solution is accepted to update the historical solution $\mathbf{w}^{(i)}$ only if it yields a superior objective value, i.e.,
\begin{equation}
	\mathbf{w}^{(i+1)} = 
	\begin{cases} 
		\mathbf{w}_{\mathrm{cand}}, & \text{if } \left| \mathbf{h}_{\mathrm{B}}^{H} \mathbf{w}_{\mathrm{cand}}\right| ^2 > \left| \mathbf{h}_{\mathrm{B}}^{H} \mathbf{w}^{(i)}\right| ^2, \\ 
		\mathbf{w}^{(i)}, & \text{otherwise}.
	\end{cases}
\end{equation}

\vspace{-0.2cm}
\subsection{Receive Antenna Orientation Optimization}

For fixed $\mathbf{p}_{\mathrm{A}}$, $\mathbf{u}_{\mathrm{A}}$, and $\mathbf{w}$, Bob's receive antenna orientation $\mathbf{u}_{\mathrm{B}}$ exclusively impacts the polarization matching efficiency, denoted as $\eta(\theta_{m,\mathrm{B}}^{\mathrm{rx}}, \alpha_{m,\mathrm{B}})$ in \eqref{polarization matching efficiency}, within the Alice-to-Bob channel gain $\mathbf{h}_{\mathrm{B}}$, while remaining strictly decoupled from the Alice-to-Willie channel gain $\mathbf{h}_{\mathrm{W}}$. Consequently, the covertness constraint in \eqref{eq_P0_c2} of problem $\mathrm{P}0$ is inherently satisfied within this subproblem. From the perspective of maximizing the covert communication rate, this subproblem is mathematically equivalent to maximizing the Bob's legitimate received power. Therefore, it can be reformulated as the following optimization problem over a spherical manifold, i.e.,

\vspace{-0.5cm}	
\begin{subequations}
	\begin{align}
		\mathrm{P}2:\;  \max_{\mathbf{u}_{\mathrm{B}}} \quad & \left| \mathbf{h}_{\mathrm{B}}^{H}(\mathbf{u}_{\mathrm{B}}) \mathbf{w}\right|^2 \label{P2-objective function}\\
		\text{s.t.} \quad\,\, & \left\| \mathbf{u}_{\mathrm{B}}\right\| ^2 = 1.\label{P2-constraint}
	\end{align}
\end{subequations}
\vspace{-0.6cm}	

\noindent In light of 3D unit-sphere constraint \eqref{P2-constraint} imposed on $\mathbf{u}_{\mathrm{B}}$, subproblem $\mathrm{P}2$ constitutes a typical manifold optimization problem over the Riemannian manifold $\mathcal{S} = \{\mathbf{u} \in \mathbb{R}^3 \mid \mathbf{u}^{T} \mathbf{u} = 1\}$. This can be efficiently solved by employing the RGA algorithm. Based on \cite{ZhuZ2023}, let us first define the objective function as 
\begin{equation}\label{RGA-objective function}
	f(\mathbf{u}_{\mathrm{B}}) = \left| \mathbf{h}_{\mathrm{B}}^{H}(\mathbf{u}_{\mathrm{B}}) \mathbf{w}\right|^2.
\end{equation}
\vspace{-0.5cm}	

During the $i$-th outer iteration of the AO framework, let $r$ denote the inner iteration index for the current manifold optimization process. 
At the $r$-th iteration, owing to the highly nonlinear nature of the channel polarization matching efficiency in \eqref{polarization matching efficiency}, deriving the analytical gradient of objective function \eqref{RGA-objective function} becomes mathematically intractable. To circumvent this difficulty, we use the automatic differentiation (AD) technique to calculate the Euclidean gradient $\nabla f\left( \mathbf{u}_{\mathrm{B}}^{(r)}\right)$. This Euclidean gradient is subsequently projected onto the tangent space $T_{\mathbf{u}_{\mathrm{B}}^{(r)}}\mathcal{S}$ at the current operating point $\mathbf{u}_{\mathrm{B}}^{(r)}$ to acquire the corresponding Riemannian gradient, i.e.,
\begin{align}
	\operatorname{grad}f\left(\mathbf{u}_{\mathrm{B}}^{(r)}\right) &= \mathcal{P}_{T_{\mathbf{u}_{\mathrm{B}}^{(r)}}\mathcal{S}} \left( \nabla f\left( \mathbf{u}_{\mathrm{B}}^{(r)}\right) \right)  \notag \\
	&=\left( \mathbf{I}_3 - \mathbf{u}_{\mathrm{B}}^{(r)}\left( \mathbf{u}_{\mathrm{B}}^{(r)}\right) ^{T}\right)  \nabla f\left( \mathbf{u}_{\mathrm{B}}^{(r)}\right).
\end{align}

Upon acquiring the search direction, a step update is executed along the Riemannian gradient. The updated point within the tangent space is then re-projected back onto the unit spherical manifold $\mathcal{S}$ via a retraction operation. Specifically, the update rule for the $r$-th iteration is expressed as
\begin{align}\label{RGA}
	\mathbf{u}_{\mathrm{B}}^{(r+1)} &= \operatorname{Retr}_{\mathbf{u}_{\mathrm{B}}^{(r)}}\left( \delta^{(r)} \operatorname{grad} f\left( \mathbf{u}_{\mathrm{B}}^{(r)}\right) \right) \notag \\
	&= \frac{\mathbf{u}_{\mathrm{B}}^{(r)} + \delta^{(r)} \operatorname{grad} f\left( \mathbf{u}_{\mathrm{B}}^{(r)}\right)}{\left\| \mathbf{u}_{\mathrm{B}}^{(r)} + \delta^{(r)} \operatorname{grad} f\left( \mathbf{u}_{\mathrm{B}}^{(r)}\right) \right\|}.
\end{align}

To guarantee the monotonic convergence of the RGA algorithm, the dynamic iteration step size $\delta^{(r)}$ is determined according to the Armijo backtracking line search criterion, which necessitates strict adherence to the following sufficient increase condition \cite{ZhuZ2023}, i.e.,

\vspace{-0.5cm}	
\begin{multline}\label{sufficient increase condition}
	f\left( \operatorname{Retr}_{\mathbf{u}_{\mathrm{B}}^{(r)}}\left( \delta^{(r)} \operatorname{grad} f\left( \mathbf{u}_{\mathrm{B}}^{(r)}\right) \right) \right) \\
	\ge f\left( \mathbf{u}_{\mathrm{B}}^{(r)}\right) + c \delta^{(r)} \left\| \operatorname{grad} f\left( \mathbf{u}_{\mathrm{B}}^{(r)}\right) \right\|^2.
\end{multline}
\vspace{-0.5cm}	

\noindent where $c \in (0,1)$ denotes the acceptance threshold for the line search. During each iteration, the step size $\delta^{(r)}$ is iteratively scaled down until \eqref{sufficient increase condition} holds, thereby rigorously ensuring a steady ascent of objective function \eqref{RGA-objective function}.

\vspace{-0.1cm}
\subsection{MA Position Optimization}

For fixed $\mathbf{u}_{\mathrm{A}}$, $\mathbf{u}_{\mathrm{B}}$, and $\mathbf{w}$, the subproblem to optimize Alice's MA positions $\mathbf{p}_{\mathrm{A}} = \{\mathbf{p}_m\}_{m=1}^M$ is formulated as
\begin{subequations}
	\begin{align}
		\mathrm{P}3:\;  \max_{\mathbf{p}_{\mathrm{A}}} \quad & \left| \mathbf{h}_{\mathrm{B}}^{H}(\mathbf{p}_{\mathrm{A}})\mathbf{w}\right| ^2 \label{eq_P3_c0}\\
		\text{s.t.} \quad\, & \left| \mathbf{h}_{\mathrm{B}}^{H}(\mathbf{p}_{\mathrm{A}})\mathbf{w}\right| ^2 \ge \rho \sigma_0^2 \beta, \label{eq_P3_c1}\\
		& \left| \mathbf{h}_{\mathrm{W}}^{H}(\mathbf{p}_{\mathrm{A}})\mathbf{w}\right| ^2 \le P_{\mathrm{th}}, \label{eq_P3_c2}\\
		& \eqref{eq_P0_c4}, \eqref{eq_P0_c5}.
	\end{align}
\end{subequations}

The non-convexity of subproblem $\mathrm{P}3$ primarily originates from the exponential phase terms and constraint \eqref{eq_P0_c4}. To circumvent this intractability, the SCA framework is invoked \cite{JiangC2025}. Let $q$ denote the iteration index for the SCA optimization process. To address the non-convexity induced by the phase terms, the wave vector for receiving node $k$ is defined as
\begin{equation}
	\mathbf{v}_k = \frac{2\pi}{\lambda} \frac{\mathbf{p}_k}{\left\| \mathbf{p}_k\right\| }.
\end{equation}

At a given local operating point $\mathbf{p}_m^{(q)}$ during the $q$-th SCA iteration, a first-order Taylor expansion is performed on the non-convex exponential term, which yields
\begin{equation}\label{eq:exponential term}
	e^{j\mathbf{v}_k^T\mathbf{p}_m} \approx e^{j\mathbf{v}_k^T\mathbf{p}_m^{(q)}} \left( 1 + j\mathbf{v}_k^T \left( \mathbf{p}_m - \mathbf{p}_m^{(q)} \right) \right).
\end{equation}

Due to the far-field assumption, path loss, polarization matching efficiency, and the beamforming vector are marginally influenced by infinitesimal spatial variations. These factors are aggregated into a single complex constant $c_{m,k}$. This tightly concentrates the optimization focus on the highly sensitive geometric phase. Therefore, the noise-free received signal component at receiving node $k$, denoted by $g_k(\mathbf{p}_{\mathrm{A}}) = \mathbf{h}_k^{H}(\mathbf{p}_{\mathrm{A}})\mathbf{w}$, can be locally linearized as
\begin{equation}
	\negmedspace\negmedspace\negmedspace\tilde{g}_k(\mathbf{p}_{\mathrm{A}}) \negmedspace=\negmedspace \sum_{m=1}^M\negmedspace c_{m,k} e^{j \mathbf{v}_{k}^{T} \mathbf{p}_m^{(q)}}\negmedspace \left( 1 + j \mathbf{v}_{k}^{T} \left( \mathbf{p}_m - \mathbf{p}_m^{(q)}\right) \right).
\end{equation}
Under this approximation, \eqref{eq_P3_c2} is rigorously transformed into a legitimate convex quadratic constraint $|\tilde{g}_{\mathrm{W}}(\mathbf{p}_{\mathrm{A}})|^2 \le P_{\mathrm{th}}$.
However, the lower bound of $|\tilde{g}_{\mathrm{B}}(\mathbf{p}_{\mathrm{A}})|^2$, which is tightly coupled in both \eqref{eq_P3_c0} and \eqref{eq_P3_c1}, remains strictly within the non-convex domain. Guided by the Minorization-Maximization (MM) theoretical framework \cite{SunY2017}, to ensure the monotonic convergence of the SCA algorithm, the constructed local surrogate function $\mathcal{L}_{\mathrm{B}}(\mathbf{p}_{\mathrm{A}})$ must strictly satisfy three core mathematical conditions at local point $\mathbf{p}_{\mathrm{A}}^{(q)}$: global lower bound, local equality, and local gradient equality. These are respectively given by
\begin{subequations}
	\begin{align}
		&\mathcal{L}_{\mathrm{B}}\left( \mathbf{p}_{\mathrm{A}}\right) \le \left| \tilde{g}_{\mathrm{B}}(\mathbf{p}_{\mathrm{A}})\right| ^2, \quad \label{eq_MM1}\\
		&\mathcal{L}_{\mathrm{B}}\left( \mathbf{p}_{\mathrm{A}}^{(q)}\right) = \left| \tilde{g}_{\mathrm{B}}(\mathbf{p}_{\mathrm{A}}^{(q)})\right| ^2, \label{eq_MM2}\\
		&\nabla_{\mathbf{p}_{\mathrm{A}}} \mathcal{L}_{\mathrm{B}}\left( \mathbf{p}_{\mathrm{A}}^{(q)}\right) = \nabla_{\mathbf{p}_{\mathrm{A}}} \left| \tilde{g}_{\mathrm{B}}(\mathbf{p}_{\mathrm{A}}^{(q)})\right| ^2.\label{eq_MM3}
	\end{align}
\end{subequations}

Exploiting the global lower bound property of the first-order Taylor expansion for convex function $f(x)=\left| x\right| ^2$, we extract the linear surrogate function that strictly adheres to conditions \eqref{eq_MM1}-\eqref{eq_MM3} at local point $\tilde{g}_{\mathrm{B}}^{(q)}$, i.e.,
\begin{equation}\label{eq:3.1.1}
	\negmedspace\negmedspace\negmedspace\left| \tilde{g}_{\mathrm{B}}(\mathbf{p}_{\mathrm{A}})\right|^2 \ge 2\Re\left\lbrace \left( \tilde{g}_{\mathrm{B}}^{(q)}\right)^{\ast}\negmedspace \tilde{g}_{\mathrm{B}}\left( \mathbf{p}_{\mathrm{A}}\right) \right\rbrace  \negmedspace-\negmedspace \left| \tilde{g}_{\mathrm{B}}^{(q)}\right|^2 \negmedspace\triangleq\negmedspace \mathcal{L}_{\mathrm{B}}\left( \mathbf{p}_{\mathrm{A}}\right).
\end{equation}

By the same token, concerning the non-convex inter-MA spacing constraint in \eqref{eq_P0_c4}, by leveraging the first-order property of convex function $f(\mathbf{x}) = \|\mathbf{x}\|^2$, it can be conservatively approximated by the following linear inequality constraint at local point $\mathbf{p}^{(q)}$, i.e.,
\begin{equation}\label{eq:P3_1_c4.1}
	\begin{split}
		& \left\| \mathbf{p}_m^{(q)} - \mathbf{p}_{m'}^{(q)}\right\|^2 + 2\left( \mathbf{p}_m^{(q)} - \mathbf{p}_{m'}^{(q)}\right)^T \\
		& \qquad \times \left[\left( \mathbf{p}_m - \mathbf{p}_{m'}\right) - \left( \mathbf{p}_m^{(q)} - \mathbf{p}_{m'}^{(q)}\right) \right]  \ge d_{\min}^2.
	\end{split}
\end{equation}

Combining the above derivations, during the $q$-th SCA iteration, $\mathrm{P}3$ is  recast into the following convex QCQP problem

\vspace{-0.4cm}
\begin{subequations}\label{eq:P3_1}
	\begin{align}
		\mathrm{P}3.1:\;  \max_{\mathbf{p}_{\mathrm{A}}} \quad & \mathcal{L}_{\mathrm{B}}^{(q)}(\mathbf{p}_{\mathrm{A}}) \label{eq:P3_1_obj}\\
		\text{s.t.} \quad & \mathcal{L}_{\mathrm{B}}^{(q)}(\mathbf{p}_{\mathrm{A}}) \ge \rho \sigma_0^2 \beta, \label{eq:P3_1_c1}\\
		& |\tilde{g}_{\mathrm{W}}(\mathbf{p}_{\mathrm{A}})|^2 \le P_{\mathrm{th}}, \label{eq:P3_1_c2}\\
		& \|\mathbf{p}_m - \mathbf{p}_m^{(q)}\|^2 \le \Delta^2, \label{eq:P3_1_c3}\\
		& \text{\eqref{eq:P3_1_c4.1}, \eqref{eq_P0_c5}}, \label{eq:P3_1_c4}
	\end{align}
\end{subequations}
where $\Delta$ is the trust-region radius, specifically imposed to restrict the positional update step size. This guarantees the validity of local Taylor approximations in \eqref{eq:exponential term} and \eqref{eq:3.1.1}-\eqref{eq:P3_1_c4.1}, thereby ensuring the stable convergence of the SCA algorithm. By solving convex problem $\mathrm{P}3.1$ in each SCA iteration, the MA positions can be updated. To rigorously verify the convergence of the proposed SCA-based approach, we present \textbf{Theorem \ref{theo1}} to establish its theoretical properties.

\begin{myTheo}\label{theo1}
	At each SCA iteration $q$, the optimal solution $\mathbf{p}_{\mathrm{A}}^{(q+1)}$ obtained by solving problem $\mathrm{P}3.1$ guarantees a monotonically non-decreasing sequence for the objective function value of subproblem $\mathrm{P}3$, i.e., $\left| \mathbf{h}_{\mathrm{B}}^{H}\left( \mathbf{p}_{\mathrm{A}}^{(q+1)}\right) \mathbf{w}\right| ^2 \ge \left| \mathbf{h}_{\mathrm{B}}^{H}\left( \mathbf{p}_{\mathrm{A}}^{(q)}\right) \mathbf{w}\right| ^2$. Coupled with the boundedness of the feasible region, the proposed SCA algorithm steadily converges to a Karush-Kuhn-Tucker (KKT) stationary point of $\mathrm{P}3$.
\end{myTheo}
\begin{proof}
	Let $\mathcal{D}$ and $\mathcal{D}^{(q)}$ denote the feasible sets of $\mathrm{P}3$ and $\mathrm{P}3.1$, respectively. The first-order Taylor relaxation for \eqref{eq_P0_c4} constitutes a conservative approximation, yielding $\mathcal{D}^{(q)} \subseteq \mathcal{D}$. Thus, the updated solution remains strictly feasible, ensuring $\mathbf{p}_{\mathrm{A}}^{(q+1)} \in \mathcal{D}$.
	Furthermore, since $\mathbf{p}_{\mathrm{A}}^{(q+1)}$ is the optimal solution that maximizes the surrogate function $\mathcal{L}_{\mathrm{B}}^{(q)}(\mathbf{p}_{\mathrm{A}})$ over $\mathcal{D}^{(q)}$, we can establish the following rigorous inequality chain based on the MM conditions:
	\begin{equation}
		\begin{aligned}
			\negmedspace\left| \mathbf{h}_{\mathrm{B}}^{H}\left( \mathbf{p}_{\mathrm{A}}^{(q+1)}\right) \mathbf{w}\right| ^2 &\overset{(a)}{\ge} \mathcal{L}_{\mathrm{B}}^{(q)}\left( \mathbf{p}_{\mathrm{A}}^{(q+1)}\right) \\
			&\overset{(b)}{\ge} \mathcal{L}_{\mathrm{B}}^{(q)}\left( \mathbf{p}_{\mathrm{A}}^{(q)}\right) \overset{(c)}{=} \left| \mathbf{h}_{\mathrm{B}}^{H}\left( \mathbf{p}_{\mathrm{A}}^{(q)}\right) \mathbf{w}\right|^2,
		\end{aligned}
	\end{equation}
	where $(a)$ and $(c)$ originate from \eqref{eq_MM1} and \eqref{eq_MM2}, respectively, while $(b)$ is guaranteed by the optimality of $\mathbf{p}_{\mathrm{A}}^{(q+1)}$ for $\mathrm{P}3.1$.
	
	Due to the free-space path loss in \eqref{basic complex channel gain} and the bounded feasible region defined by constraint \eqref{eq_P0_c5}, the monotonically non-decreasing sequence, i.e., $\{|\mathbf{h}_B^H(\mathbf{p}_A^{(q)})\mathbf{w}|^2\}_{q=1}^{\infty}$ as defined in \eqref{eq_P3_c0}, is inherently upper-bounded. According to the Monotone Convergence Theorem and \eqref{eq_MM3}, the algorithm strictly converges to a KKT stationary point.
\end{proof}

\vspace{-0.3cm}
\subsection{MA Orientation Optimization}

For fixed $\mathbf{p}_{\mathrm{A}}$, $\mathbf{u}_{\mathrm{B}}$, and $\mathbf{w}$, the subproblem pertaining to the optimization of Alice's transmit antenna orientation $\mathbf{u}_{\mathrm{A}} = \{\mathbf{u}_m\}_{m=1}^M$ can be formulated as
\begin{subequations}
	\begin{align}
		\mathrm{P}4:\;  \max_{\mathbf{u}_{\mathrm{A}}} \quad & |\mathbf{h}_{\mathrm{B}}^{H}(\mathbf{u}_{\mathrm{A}})\mathbf{w}|^2 \label{eq_P4_c0}\\
		\text{s.t.} \quad & |\mathbf{h}_{\mathrm{B}}^{H}(\mathbf{u}_{\mathrm{A}})\mathbf{w}|^2 \ge \rho \sigma_0^2 \beta, \label{eq_P4_c1}\\
		& |\mathbf{h}_{\mathrm{W}}^{H}(\mathbf{u}_{\mathrm{A}})\mathbf{w}|^2 \le P_{\mathrm{th}}, \label{eq_P4_c2}\\
		& \|\mathbf{u}_m\|^2 = 1.\label{eq_P4_c3}
	\end{align}
\end{subequations}
Subproblem $\mathrm{P}4$ entails highly coupled zero-outage and covertness constraints in \eqref{eq_P4_c1} and \eqref{eq_P4_c2}, respectively, along with a 3D unit-sphere constraint in \eqref{eq_P4_c3}. To circumvent the non-convexity induced by constraint \eqref{eq_P4_c3}, the Cartesian vector $\mathbf{u}_m$ is mapped to the spherical coordinate system, i.e.,
\begin{equation}
	\mathbf{u}_{m} = [\sin\theta_m \cos\phi_m, \sin\theta_m \sin\phi_m, \cos\theta_m]^{T},
\end{equation}
where $\theta_m \in [0, \pi]$ is the polar angle, and $\phi_m \in [0, 2\pi]$ is the azimuth angle. By defining a $2M \times 1$ real-valued column vector as
\begin{equation}
	\mathbf{\Theta}_{\mathrm{A}} = [\theta_1, \phi_1, \theta_2, \phi_2, \dots, \theta_M, \phi_M]^T,
\end{equation}
this parametric substitution not only effectively reduces the dimensionality of the optimization variables from $3M$ to $2M$, but also inherently satisfies the strict equality constraint in \eqref{eq_P4_c3} across the entire real number space.

Due to the highly nonlinear coupling of objective function \eqref{eq_P4_c0} and constraints w.r.t. $\mathbf{\Theta}_{\mathrm{A}}$, a quadratic exterior penalty function method is invoked \cite{ZhouJ2026}. This explicitly transforms $\mathrm{P}4$ into the unconstrained minimization problem $\mathrm{P}4.1$, which is formulated as \eqref{eqn:P4_1}, shown at the bottom of this page.

\begin{figure*}[b] 
	\hrulefill 
	\vspace*{4pt} 
	\begin{equation}\label{eqn:P4_1}
		\mathrm{P}4.1:\min_{\mathbf{\Theta}_{\mathrm{A}}} \mathcal{F}(\mathbf{\Theta}_{\mathrm{A}}) = -|\mathbf{h}_{\mathrm{B}}^{H}(\mathbf{\Theta}_{\mathrm{A}})\mathbf{w}|^2 
		+ \chi_1 \left[ \max \left( 0, |\mathbf{h}_{\mathrm{W}}^{H}\left( \mathbf{\Theta}_{\mathrm{A}}\right) \mathbf{w}|^2 - P_{\mathrm{th}}\right) \right]^2 
		+ \chi_2 \left[ \max \left( 0, \rho \sigma_0^2 \beta - |\mathbf{h}_{\mathrm{B}}^{H}(\mathbf{\Theta}_{\mathrm{A}})\mathbf{w}|^2\right)  \right]^2
	\end{equation}
\end{figure*}

In \eqref{eqn:P4_1}, $\chi_1$ and $\chi_2$ (with $\chi_1, \chi_2 \gg 0$) represent the dynamically increasing penalty factors. The incorporated square penalty terms theoretically guarantee the $\mathcal{C}^1$-continuity of the augmented objective function $\mathcal{F}(\mathbf{\Theta}_{\mathrm{A}})$. To efficiently solve this unconstrained non-convex problem, a two-layer penalty iterative architecture is adopted:

\begin{algorithm}[t]
	\caption{Two-Layer Penalty Method for MA Orientation Optimization}
	\label{alg:penalty_bfgs}
	%\small
	\textbf{Input:} Initial $\mathbf{\Theta}_{\mathrm{A}}^{(0)}$, penalty factors $\chi_1^{(0)}, \chi_2^{(0)}$, params $\xi, \zeta, \chi_{\max}$, tolerances $\epsilon_1, \epsilon_2$, max iteration $T_{\max}$\;
	\textbf{Initialization:} Outer iteration index $t = 0$\;
	\Repeat{$\|\mathbf{\Theta}_{\mathrm{A}}^{(t)} - \mathbf{\Theta}_{\mathrm{A}}^{(t-1)}\| \le \epsilon_2$ \textnormal{or} $t \ge T_{\max}$}{
		Set $j \!=\! 0$, $\mathbf{H}_0 \!=\! \mathbf{I}$, current inner start point $\mathbf{\Theta}_{\mathrm{A}}^{(0)} \!=\! \mathbf{\Theta}_{\mathrm{A}}^{(t)}$, and construct $\mathcal{F}(\mathbf{\Theta}_{\mathrm{A}})$ in \eqref{eqn:P4_1}\;
		\Repeat{$\|\mathbf{g}_j\| \le \epsilon_1$}{
			Calculate AD gradient $\mathbf{g}_j \!=\! \nabla \mathcal{F}(\mathbf{\Theta}_{\mathrm{A}}^{(j)})$, descent direction $\mathbf{d}_j \!=\! -\mathbf{H}_j\mathbf{g}_j$\;
			Find Armijo step size $\alpha_j$, update $\mathbf{\Theta}_{\mathrm{A}}^{(j+1)}$ via $\mathbf{\Theta}_{\mathrm{A}}^{(j+1)} \!=\! \mathbf{\Theta}_{\mathrm{A}}^{(j)} + \alpha_j \mathbf{d}_j$\;
			Calculate $\mathbf{s}_j, \mathbf{y}_j$ in \eqref{SY} and update $\mathbf{H}_{j+1}$ in \eqref{SMF}\;
			Update inner index: $j \leftarrow j+1$\;
		}
		Record inner solution: $\mathbf{\Theta}_{\mathrm{A}}^{(t+1)} \!=\! \mathbf{\Theta}_{\mathrm{A}}^{(j)}$\;
		Amplify penalties via \eqref{Penalty Factor Update Method}: $\chi_1^{(t+1)}, \chi_2^{(t+1)}$ bounded by $\chi_{\max}$\;
		Update outer index: $t \leftarrow t+1$\;
	}
	\textbf{Output:} Map converged angle $\mathbf{\Theta}_{\mathrm{A}}^{\star}$ to Cartesian vector $\mathbf{u}_{\mathrm{A}}^{\star}$\;
\end{algorithm}

\noindent \textbf{$\bullet$ Inner Layer: BFGS Quasi-Newton Optimization}

For given outer-layer penalty factors, the inner layer seeks the local minimum of $\mathcal{F}(\mathbf{\Theta}_{\mathrm{A}})$. To avoid the substantial computational overhead and truncation errors associated with analytically deriving the second-order derivative (Hessian matrix) for complex channel gain in \eqref{LoS channel vector}, the BFGS quasi-Newton method is utilized \cite{AnD2025}. This method approximates the inverse Hessian matrix, denoted by $\mathbf{H}_j$ (where $j$ is the inner iteration index), via first-order gradient iterations.

In the $j$-th iteration, we use the AD technique to calculate the precise Euclidean gradient $\mathbf{g}_j = \nabla \mathcal{F}(\mathbf{\Theta}_{\mathrm{A}}^{(j)})$, thereby determining the descent direction $\mathbf{d}_j = -\mathbf{H}_j \mathbf{g}_j$. The update step size $\alpha_j$ is determined by the Armijo backtracking line search, which strictly necessitates the fulfillment of the sufficient decrease condition:
\begin{equation}
	\mathcal{F}(\mathbf{\Theta}_{\mathrm{A}}^{(j)} + \alpha_j \mathbf{d}_j) \le \mathcal{F}(\mathbf{\Theta}_{\mathrm{A}}^{(j)}) + \xi \alpha_j \mathbf{g}_j^{T} \mathbf{d}_j,
\end{equation}
where $\xi \in (0, 0.5)$ serves as the control parameter for the line search. Then, the angular variables are updated as $\mathbf{\Theta}_{\mathrm{A}}^{(j+1)} = \mathbf{\Theta}_{\mathrm{A}}^{(j)} + \alpha_j \mathbf{d}_j$. Defining the position difference vector $\mathbf{s}_j$ and the gradient difference vector $\mathbf{y}_j$, respectively, as
\begin{equation}\label{SY}
	\mathbf{s}_j = \mathbf{\Theta}_{\mathrm{A}}^{(j+1)} - \mathbf{\Theta}_{\mathrm{A}}^{(j)}, \quad \mathbf{y}_j = \mathbf{g}_{j+1} - \mathbf{g}_j,
\end{equation}
the inverse Hessian matrix $\mathbf{H}_{j+1}$ is smoothly updated in accordance with the Sherman-Morrison formula, i.e.,
\begin{equation}\label{SMF}
	\mathbf{H}_{j+1} = \left(\mathbf{I} - \frac{\mathbf{s}_j \mathbf{y}_j^{T}}{\mathbf{y}_j^{T} \mathbf{s}_j}\right) \mathbf{H}_j \left(\mathbf{I} - \frac{\mathbf{y}_j \mathbf{s}_j^{T}}{\mathbf{y}_j^{T} \mathbf{s}_j}\right) + \frac{\mathbf{s}_j \mathbf{s}_j^{T}}{\mathbf{y}_j^{T} \mathbf{s}_j}.
\end{equation}
This update mechanism not only effectively avoids the analytical derivation errors intrinsic to complex channel gain in \eqref{LoS channel vector}, but also equips the inner-layer optimization with a superlinear convergence rate.

\noindent \textbf{$\bullet$ Outer Layer: Penalty Factor Update}

Upon the convergence of the inner iteration, the outer iteration dynamically increments the penalty factors by an amplification rate $\zeta > 1$, given by
\begin{equation}	\label{Penalty Factor Update Method}
	\chi_1^{(t+1)} = \zeta \chi_1^{(t)}, \quad \chi_2^{(t+1)} = \zeta \chi_2^{(t)},
\end{equation}
where $t$ denotes the outer iteration index. The monotonically increasing penalty factors drive the optimization trajectory to converge towards the feasible region in  \eqref{eq_P4_c1}-\eqref{eq_P4_c2}. To avert numerical overflow caused by the ill-conditioning of the Hessian matrix, an upper-bound threshold $\chi_{\max}$ is enforced.

Given the non-convexity of $\mathrm{P}4$, the AO framework consistently employs the high-quality solution from the previous round as the initial point for each iteration. The complete procedure for solving $\mathrm{P}4$ is summarized in \textbf{Algorithm \ref{alg:penalty_bfgs}}. Through the optimization of the transmit MA orientation, Alice can proactively suppress the signal power leaked to Willie by exploiting spatial polarization mismatch, thereby accomplishing more reliable covert communication.

\begin{algorithm}[t]
	\caption{AO-Based Joint Optimization Algorithm}
	\label{alg:JDA}
	%\small
	\textbf{Input:} Initial feasible solution $\mathbf{w}^{(0)}, \mathbf{u}_{\mathrm{B}}^{(0)}, \mathbf{p}_{\mathrm{A}}^{(0)}, \mathbf{u}_{\mathrm{A}}^{(0)}$, tolerance $\gamma$, max iteration $I_{\max}$\;
	\textbf{Initialization:} Iteration index $i = 0$, initial covert rate $R_{\mathrm{B}}^{(0)}$\;
	\Repeat{$( |R_{\mathrm{B}}^{(i)} - R_{\mathrm{B}}^{(i-1)}|)/ R_{\mathrm{B}}^{(i-1)} \le \gamma$ \textnormal{\textbf{or}} $i \ge I_{\max}$}{
		Solve problem $\mathrm{P}1.1$ with fixed $\mathbf{u}_{\mathrm{B}}^{(i)}, \mathbf{p}_{\mathrm{A}}^{(i)}, \mathbf{u}_{\mathrm{A}}^{(i)}$, and recover $\mathbf{w}^{(i+1)}$ via \eqref{EVD} or \textbf{Lemma \ref{lemma1}}\;
		Update $\mathbf{u}_{\mathrm{B}}^{(i+1)}$ by solving subproblem $\mathrm{P}2$ via RGA rule in \eqref{RGA} with fixed $\mathbf{w}^{(i+1)}, \mathbf{p}_{\mathrm{A}}^{(i)}, \mathbf{u}_{\mathrm{A}}^{(i)}$\;
		Update $\mathbf{p}_{\mathrm{A}}^{(i+1)}$ by solving problem $\mathrm{P}3.1$ via inner SCA framework with fixed $\mathbf{w}^{(i+1)}, \mathbf{u}_{\mathrm{B}}^{(i+1)}, \mathbf{u}_{\mathrm{A}}^{(i)}$\;
		Update $\mathbf{u}_{\mathrm{A}}^{(i+1)}$ by executing \textbf{Algorithm \ref{alg:penalty_bfgs}} with fixed $\mathbf{w}^{(i+1)}, \mathbf{u}_{\mathrm{B}}^{(i+1)}, \mathbf{p}_{\mathrm{A}}^{(i+1)}$\;
		Calculate current $R_{\mathrm{B}}^{(i+1)}$\;
		Update iteration index: $i \leftarrow i+1$\;
	}
	\textbf{Output:} Converged solution $\mathbf{w}^{\star} = \mathbf{w}^{(i)}$, $\mathbf{u}_{\mathrm{B}}^{\star} = \mathbf{u}_{\mathrm{B}}^{(i)}$, $\mathbf{p}_{\mathrm{A}}^{\star} = \mathbf{p}_{\mathrm{A}}^{(i)}$, and $\mathbf{u}_{\mathrm{A}}^{\star} = \mathbf{u}_{\mathrm{A}}^{(i)}$\;
\end{algorithm}

\vspace{-0.2cm}
\subsection{Overall Algorithm and Complexity Analysis}

Exploiting the tractability of these four subproblems, the proposed AO framework iteratively solves them to yield an efficient solution to $\mathrm{P}0$. The joint optimization procedure is summarized in \textbf{Algorithm \ref{alg:JDA}}. The process initiates by solving the relaxed SDP problem $\mathrm{P}1.1$ to obtain the transmit beamforming $\mathbf{w}^{(i+1)}$ given the variable set $\{\mathbf{u}_{\mathrm{B}}^{(i)}, \mathbf{p}_{\mathrm{A}}^{(i)}, \mathbf{u}_{\mathrm{A}}^{(i)}\}$ at the $i$-th iteration. Relying on this newly obtained beamforming vector, the RGA method is invoked to optimize Bob's antenna orientation $\mathbf{u}_{\mathrm{B}}^{(i+1)}$ over the spherical manifold formulated in subproblem $\mathrm{P}2$. The algorithm proceeds to execute an inner SCA process, iteratively refining Alice's MA positions $\mathbf{p}_{\mathrm{A}}^{(i+1)}$ via the convexified problem $\mathrm{P}3.1$. Ultimately, conditioned on the newly updated variable set $\{\mathbf{w}^{(i+1)}, \mathbf{u}_{\mathrm{B}}^{(i+1)}, \mathbf{p}_{\mathrm{A}}^{(i+1)}\}$, the two-layer penalty approach outlined in \textbf{Algorithm \ref{alg:penalty_bfgs}} is executed to determine the MA orientation $\mathbf{u}_{\mathrm{A}}^{(i+1)}$. The above alternating process proceeds iteratively until the convergence criterion specified in \textbf{Algorithm \ref{alg:JDA}} is met, eventually yielding the optimized variable set $\{\mathbf{w}^{\star}, \mathbf{u}_B^{\star}, \mathbf{p}_A^{\star}, \mathbf{u}_A^{\star}\}$ for $\mathrm{P}0$.

\textit{Complexity Analysis:} The overall computational complexity of \textbf{Algorithm \ref{alg:JDA}} is dominated by the computational overhead of four subproblems during each alternating iteration. Recall that Alice has $M$ transmit MAs. For transmit beamforming optimization, solving the SDP problem $\mathrm{P}1.1$ with an $M \times M$ covariance matrix variable via the interior-point method yields a worst-case complexity of approximately $\mathcal{O}(M^{3.5})$. Regarding Bob’s antenna orientation optimization, while the variable dimension for manifold optimization is only 3, the computation of the objective function and Riemannian gradient in each iteration involves inner products of $M$-dimensional vectors. Thus, the complexity of a single RGA step is $\mathcal{O}(I_{\mathrm{B}} M)$, where $I_{\mathrm{B}}$ denotes the number of line search steps. For MA position optimization, problem $\mathrm{P}3.1$ contains $3M$ continuous variables. Assuming that $I_{\mathrm{SCA}}$ denotes the number of inner SCA iterations, solving $\mathrm{P}3.1$ entails a complexity of $\mathcal{O}(I_{\mathrm{SCA}}(3M)^{3.5})$. In MA orientation optimization, solving the penalty function problem $\mathrm{P}4.1$ is mathematically equivalent to updating $2M$ angular variables utilizing the quasi-Newton method. The complexity of evaluating the inverse Hessian approximation in each BFGS iteration is $\mathcal{O}((2M)^2)$. Given $I_{\mathrm{D}}$ the inner iterations, the complexity for this stage scales as $\mathcal{O}(I_{\mathrm{D}} M^2)$.

Based on the above analysis, assuming the total number of iterations for the outer AO framework is $I_{\mathrm{AO}}$, the asymptotic complexity of \textbf{Algorithm \ref{alg:JDA}} can be formally approximated as
\begin{equation}\label{algorithmic complexity}
	C_{\mathrm{total}} \approx \mathcal{O}\Big(I_{\mathrm{AO}} \big(M^{3.5} + I_{\mathrm{SCA}} \cdot (3M)^{3.5} + I_{\mathrm{D}} M^2\big)\Big).
\end{equation}

In practice, the iteration numbers $I_{\mathrm{AO}}$, $I_{\mathrm{SCA}}$, and $I_{\mathrm{D}}$ are typically small and bounded. Therefore, as indicated by \eqref{algorithmic complexity}, the overall complexity scales polynomially with the number of transmit MAs $M$, thereby ensuring its practical feasibility.

\section{Simulation Results}\label{section-simulation results and discussion}

This section performs numerical simulations to assess the effectiveness of the proposed polarization-aware MA-assisted covert communication scheme. Unless specified differently, the results presented are averaged across $N_{\mathrm{MC}}=1,000$ independent Monte Carlo channel realizations, with the random NLoS scattering element generated independently in each realization to emulate a multipath propagation environment. The proposed scheme is implemented with perfect instantaneous CSI, focusing on joint beam design over the LoS-dominant component with both geometric phase shifts and polarization matching effects incorporated. The system operates in a high-frequency regime, and the parameter choices follow the works in \cite{DeGuzmanMF2025, ChenWG2026, ChengZ2025, MaoH2025, XieW2025}. Specifically, Alice is equipped with $M=4$ transmit MAs, with carrier wavelength $\lambda=0.01$~m, cubic movable region $\Omega$ of edge length $L=100\lambda$, and minimum inter-antenna spacing $d_{\min}=\lambda/2$. Bob and Willie are located at $\mathbf{p}_{\mathrm{B}}=[200,20,10]^T$~m and $\mathbf{p}_{\mathrm{W}}=[-180,10,20]^T$~m, respectively, with Willie's fixed antenna orientation $\mathbf{u}_{\mathrm{W}}=[3,7,9]^T/\|[3,7,9]^T\|$. Other simulation parameters are set as: Rician factor $K=20$~dB, antenna factor $A_{\mathrm{F}}=1$, magnetic permeability $\mu_1=4\pi\times10^{-7}$~H/m, relative permittivity $\varepsilon_r=2$, nominal noise power $\sigma_0^2=-100$~dBm, noise uncertainty $\rho=2$, maximum transmit power $P_{\max}=20$~dBm, covertness parameter $\varepsilon=0.05$, and target rate $R_{\min}=0.5$~bit/s/Hz. The main algorithmic parameters are configured as $N=200$, $\Delta=0.8\lambda$, $\chi_1^{(0)}=\chi_2^{(0)}=10^4$, $\zeta=5$, and $\gamma=10^{-8}$.

To highlight the advantages of the proposed scheme in jointly exploiting antenna displacement, polarization matching, and the coordination between the transmit- and receive-antenna orientations, four benchmark schemes are considered for comparison:

\begin{itemize}
	\item \textbf{Fixed-Position Antenna Array with Polarization (FPA-Pol):} For Alice, all $M$ transmit antennas are fixedly deployed as a uniform planar array (UPA) with an inter-antenna spacing of $\lambda/2$. Only the transmit beamforming vector $\mathbf{w}$ and the antenna orientation vectors $\mathbf{u}_{\mathrm{A}}$ and $\mathbf{u}_{\mathrm{B}}$ are optimized. This benchmark is used to assess the performance gain brought by polarization matching.
	
	\item \textbf{Movable Antenna Array without Polarization (MA-w/o-Pol):} Alice's antenna positions $\mathbf{p}_{\mathrm{A}}$ are flexibly adjusted within $\Omega$, whereas the antenna orientation vectors $\mathbf{u}_{\mathrm{A}}$ and $\mathbf{u}_{\mathrm{B}}$ are fixed. This benchmark is adopted to evaluate the gain brought by the use of transmit MAs.
	
	\item \textbf{Fixed Receiver with Polarization (Fixed-Rx-Pol):} The system jointly optimizes the transmit beamforming vector $\mathbf{w}$, Alice's MA positions $\mathbf{p}_{\mathrm{A}}$, and Alice's MA orientation vector $\mathbf{u}_{\mathrm{A}}$, while Bob's antenna orientation vector $\mathbf{u}_{\mathrm{B}}$ is fixed. This benchmark is used to quantify the contribution of receive antenna orientation optimization.
	
	\item \textbf{Fixed-Position Antenna Array without Polarization (FPA-w/o-Pol):} All $M$ antennas at Alice are fixedly deployed as a UPA with an inter-antenna spacing of $\lambda/2$, and all antenna orientations are fixed. Only the transmit beamforming vector $\mathbf{w}$ is optimized, which serves as the most basic benchmark.
\end{itemize}

\begin{figure}[t]
	\centering
	\includegraphics[scale=0.65]{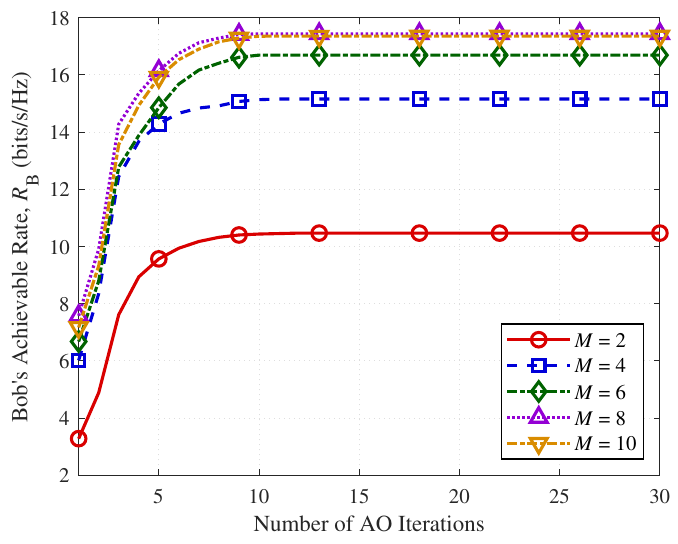}
	\vspace{-0.1cm}
	\caption{Convergence behavior of Bob's achievable covert communication rate $R_{\mathrm{B}}$ under the proposed algorithm for different numbers of transmit MAs $M$.}
	\label{fig_convergence}
	\vspace{-0.1cm}
\end{figure}

Fig. \ref{fig_convergence} shows the convergence behavior of the proposed algorithm under different numbers of transmit MAs $M$. It can be observed that all curves increase monotonically with the AO iteration index and stabilize after about $5$-$10$ iterations, which verifies that the proposed AO framework exhibits favorable convergence. As $M$ increases, both Bob's achievable covert communication rate $R_{\mathrm{B}}$ and the corresponding convergence speed are noticeably improved. This is mainly because a larger number of MAs provides more spatial DoFs for joint beamforming design, position optimization, and polarization matching, thereby yielding a stronger effective gain for the legitimate channel $\mathbf{h}_{\mathrm{B}}$. On the other hand, when $M$ is further increased, the performance gain gradually becomes saturated, indicating that the additional benefit brought by array-size expansion is limited under the constraint of minimum inter-antenna spacing $d_{\min}$. Therefore, in practical covert communication deployments, a moderate array size can achieve a desirable tradeoff between performance improvement and hardware complexity.

\begin{figure}[t]
	\centering
	\includegraphics[scale=0.65]{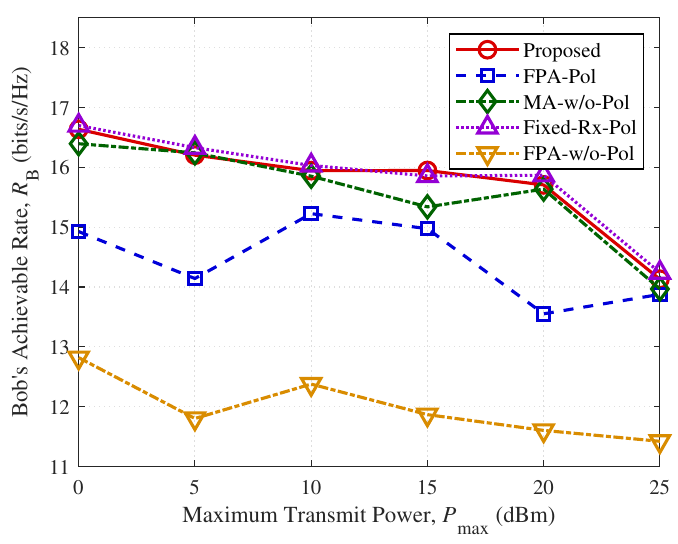}
	\vspace{-0.2cm}
	\caption{Bob's achievable covert communication rate $R_{\mathrm{B}}$ versus Alice's maximum transmit power budget $P_{\max}$.}
	\label{fig_power_budget}
	\vspace{-0.2cm}
\end{figure}

Fig. \ref{fig_power_budget} compares the impact of Alice's maximum transmit power budget $P_{\max}$ on Bob's achievable covert communication rate $R_{\mathrm{B}}$. It can be observed that, unlike conventional communication systems, in the covertness-constrained regime, increasing $P_{\max}$ does not lead to a noticeable improvement in $R_{\mathrm{B}}$ for any of the considered schemes. Instead, the achievable covert communication rate remains nearly flat and may even exhibit a slight decreasing trend. This indicates that the overall system performance is predominantly bottlenecked by the stringent covertness requirement rather than the transmit power budget. Furthermore, it is evident that the proposed scheme achieves the best, or near-best, covert communication rate over the entire power range. The MA-enabled scheme, i.e., MA-w/o-Pol, consistently outperforms the fixed-array benchmark, FPA-w/o-Pol. Moreover, after incorporating polarization-aware optimization, i.e., the proposed scheme and Fixed-Rx-Pol, $R_{\mathrm{B}}$ is further improved. These results demonstrate that the joint design of MA position adjustment and polarization coordination can effectively enhance covert communication performance for the Alice-to-Bob link under the covert constraint imposed by Willie.

\begin{figure}[t]
	\centering
	\includegraphics[scale=0.65]{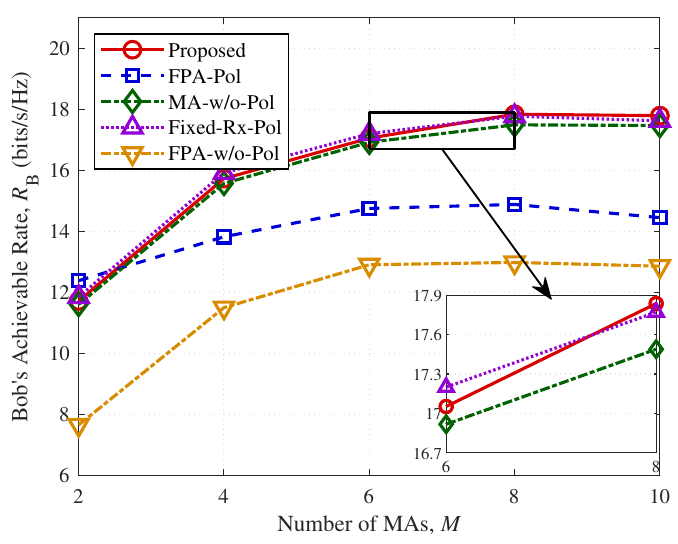}
	\vspace{-0.1cm}
	\caption{Bob's achievable covert communication rate $R_{\mathrm{B}}$ versus the number of transmit MAs $M$.}
	\label{fig_antenna_number}
	\vspace{-0.1cm}
\end{figure}

Fig. \ref{fig_antenna_number} presents the variation trend of Bob's achievable covert communication rate $R_{\mathrm{B}}$ w.r.t. the number of transmit MAs $M$. It is evident that as $M$ increases, the achievable covert communication rates across all examined schemes rise, with the performance gain becoming increasingly stable when $M \geq 8$. This indicates that once a fundamental spatial reconfiguration capability is established, the primary performance gains can be fully reaped with a moderate-scale MA array. Consequently, the proposed scheme inherently strikes a favorable trade-off between covertness performance enhancement and hardware implementation complexity, as massive array deployments are not strictly necessary. Throughout the entire range of $M$, the proposed design consistently delivers the best or near-optimal performance compared to all other schemes. In addition, the MA-w/o-Pol scheme remains superior to the fixed-array benchmark, FPA-w/o-Pol. Meanwhile, the polarization-aware schemes, FPA-Pol and Fixed-Rx-Pol, also outperform their non-polarization counterparts, FPA-w/o-Pol and MA-w/o-Pol, respectively. These results indicate that joint optimization of MA position and polarization coordination can effectively strengthen covert communication performance.

\begin{figure}[t]
	\centering
	\includegraphics[scale=0.65]{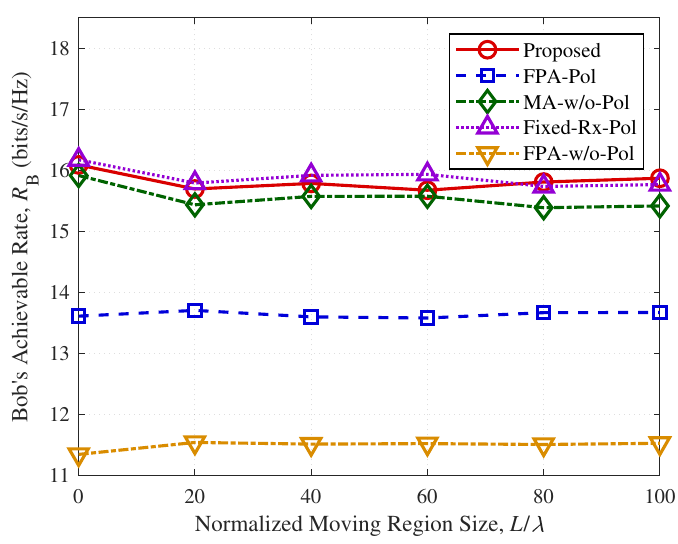}
	\vspace{-0.2cm}
	\caption{Bob's achievable covert communication rate $R_{\mathrm{B}}$ versus the normalized moving region size $L / \lambda$.}
	\label{fig_region_size}
	\vspace{-0.2cm}
\end{figure}

In Fig. \ref{fig_region_size}, we evaluate how the normalized movable-region size $L/\lambda$ affects Bob's achievable covert communication rate $R_{\mathrm{B}}$. It is evident that as $L/\lambda$ increases, the values of $R_{\mathrm{B}}$ w.r.t. all MA schemes remain almost unchanged and only exhibit slight fluctuations. This indicates that enlarging the movable region does not continuously improve the covert transmission rate; instead, the primary spatial performance gains can be effectively achieved even within a limited movable region. In comparison, the proposed scheme consistently achieves the best or near-best performance over the entire range of $L/\lambda$, and the three MA schemes as a whole are evidently superior to the other two fixed-array benchmark schemes. These results show that establishing a fundamental spatial reconfiguration capability, combined with polarization-matching design, is far more critical than relying on large-scale physical displacements.

\begin{figure}[t]
	\centering
	\includegraphics[scale=0.65]{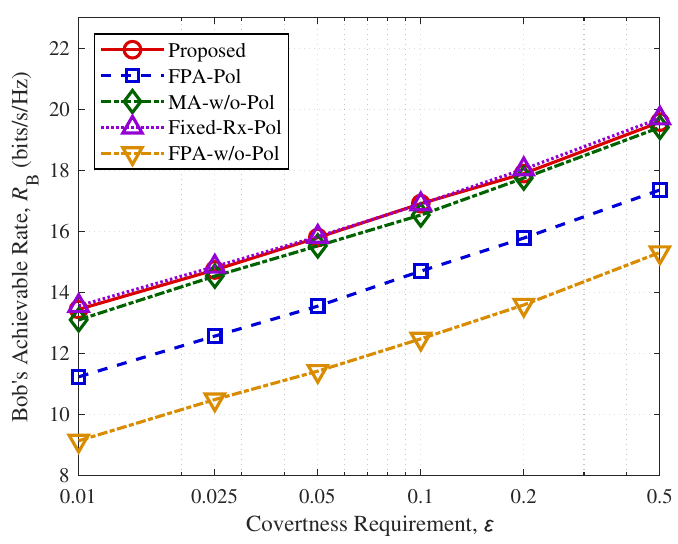}
	\vspace{-0.2cm}
	\caption{Bob's achievable covert communication rate $R_{\mathrm{B}}$ versus the covertness parameter $\varepsilon$.}
	\label{fig_covertness_parameter}
	\vspace{-0.4cm}
\end{figure}

Fig. \ref{fig_covertness_parameter} illustrates the variation of Bob's achievable covert communication rate $R_{\mathrm{B}}$ versus the covertness parameter $\varepsilon$. It can be observed that an increase in $\varepsilon$ results in a monotonic rise in $R_{\mathrm{B}}$ across all schemes, indicating that a looser covertness requirement provides a larger feasible design space and thus enhances Bob's received signal power. Furthermore, it can be seen that, under a stringent covertness regime $(\varepsilon \rightarrow 0)$, the fixed-position antenna-array schemes suffer a sharp performance degradation due to its limited spatial agility. In contrast, the three MA schemes can exploit continuous position reconfiguration and polarization coordination to severely suppress Willie's energy leakage while still maintaining a relatively high data transmission capability. These results demonstrate that the MAs and polarization-aware design can effectively mitigate the performance loss induced by the covertness constraint.

\begin{figure}[t]
	\centering
	\hspace*{0.4cm}
	\includegraphics[scale=0.58]{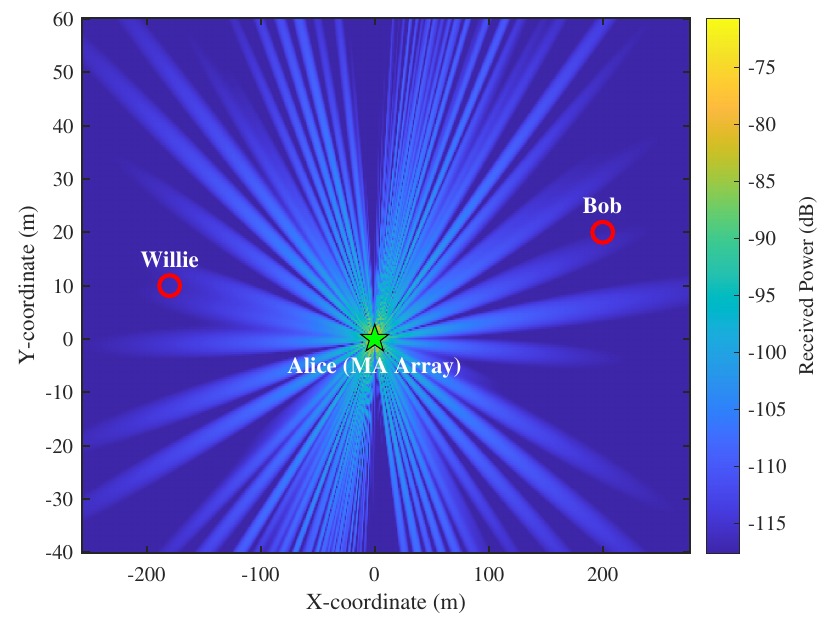}
	\hspace*{-0.4cm}
	\vspace{-0.2cm}
	\caption{Optimized 2D spatial radiation power distribution achieved by the proposed scheme.}
	\label{fig_radiation_pattern}
	\vspace{-0.3cm}
\end{figure}

Fig. \ref{fig_radiation_pattern} shows the optimized two-dimensional (2D) spatial radiation power distribution obtained by the proposed scheme. It can be seen that a highly concentrated mainlobe is successfully formed and steered toward Bob's physical location, thereby enabling efficient energy focusing in the desired direction. Meanwhile, at Willie's location, the system deliberately constructs a spatial deep null, i.e., the dark-blue region in this figure, which reduces the received leakage power to an extremely low level. These results demonstrate that the proposed scheme not only enhances the effective energy focusing toward the legitimate receiver, but also markedly suppresses the energy leakage toward the warden, thereby realizing covertness at the physical layer.

\begin{figure}[t]
	\centering
	
	\subfigure[Received power at Bob.]{
		\label{fig7a}
		\includegraphics[scale=0.58]{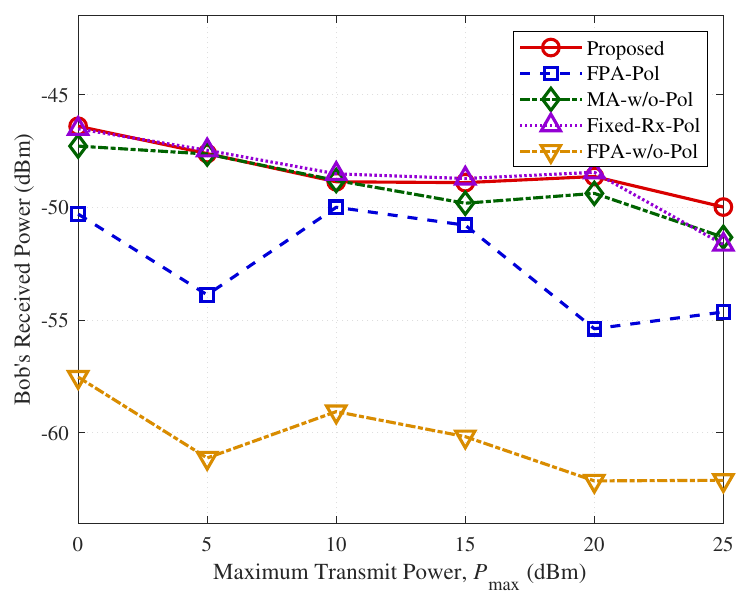}
	}
	\vspace{0.2cm} 
	\subfigure[Leakage power at Willie.]{
		\label{fig7b}
		\includegraphics[scale=0.58]{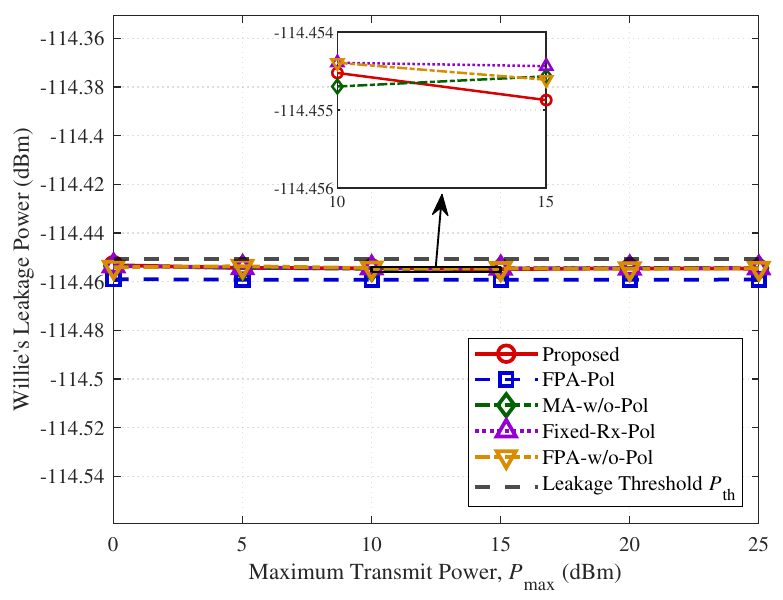}
	}
	\vspace{-0.2cm}
	\caption{Bob's received power and Willie's leakage power versus the maximum transmit power budget $P_{\max}$ under different schemes.}
	\label{fig_power_comparison}
	\vspace{-0.4cm}
\end{figure}

Fig. \ref{fig_power_comparison} illustrates how Bob's received power and Willie's leakage power vary in relation to the maximum transmit power budget $P_{\max}$ across various schemes. Notably, as $P_{\max}$ increases, the leakage power displayed in Fig. \ref{fig7b} remains consistently constrained below the covert threshold $P_{\mathrm{th}}$ for all schemes, whereas Bob's received power in Fig. \ref{fig7a} stays at a relatively high level and, for most values of $P_{\max}$, the proposed scheme achieves the best or near-best performance. In particular, compared with FPA-w/o-Pol, the proposed scheme provides an improvement of more than $10$ dBm in Bob's effective received power. This observation indicates that under the stringent covertness bottleneck, the joint optimization of MA positions, orientations, and beamforming can effectively enhance the legitimate channel gain while satisfying the covertness constraint.

\vspace{-0.1cm}
\section{Conclusion}\label{section-conclusions}
This paper investigated covert communications over high-frequency quasi-static Rician channels and proposed a spatial configuration and polarization co-design framework tailored for polarization-aware MA-assisted systems. By jointly coordinating the transmit MA positions and spatial orientations, active beamforming, and the receive antenna orientation, the proposed scheme effectively enhances the achievable covert rate at the legitimate receiver while strictly adhering to zero-outage, covertness, power budget, and physical antenna constraints. Extensive simulation results demonstrated that, compared to conventional fixed-array and position-only optimization benchmarks, the proposed approach substantially strengthens energy focusing over the legitimate link while effectively suppressing signal leakage to the warden under stringent covertness constraints. Furthermore, numerical findings revealed that the overall system performance is predominantly bottlenecked by the covertness requirement rather than the transmit power budget. Once a fundamental spatial reconfiguration capability is established, the primary performance gains can be fully reaped with a moderate-scale MA array and a limited movable region. Consequently, polarization-aware MAs strike a favorable trade-off between covertness performance enhancement and hardware implementation complexity, thereby highlighting their significant application potential for future covert high-frequency wireless transmissions.

\end{document}